\documentclass[11pt]{article}

\usepackage{hyphenat}
\usepackage{comment}
\usepackage[svgnames,dvipsnames]{xcolor}
\definecolor{lightblue}{HTML}{044E9E}
\usepackage{mathtools}
\mathtoolsset{showonlyrefs}
\usepackage{amsmath,amssymb,amsthm,bm,mathrsfs}
\usepackage{graphicx,booktabs,array,longtable,multirow,float}
\usepackage{enumerate,enumitem}
\usepackage[nopatch=footnote]{microtype}
\usepackage[round,longnamesfirst]{natbib}
\usepackage{url,xpatch}
\usepackage[breaklinks=true,hyperfootnotes=true,hypertexnames=false,colorlinks,citecolor=lightblue,urlcolor=lightblue,linkcolor=lightblue]{hyperref}

\usepackage{listings}

\lstdefinestyle{mystyle}{
    backgroundcolor=\color{white},   
    commentstyle=\color{gray},
    keywordstyle=\color{blue},
    numberstyle=\tiny\color{gray},
    stringstyle=\color{purple},
    basicstyle=\ttfamily\footnotesize,
    breakatwhitespace=false,         
    breaklines=true,                 
    captionpos=b,                    
    keepspaces=true,                 
    numbers=left,                    
    numbersep=5pt,                  
    showspaces=false,                
    showstringspaces=false,
    showtabs=false,                  
    tabsize=2
}

\usepackage{placeins}
\usepackage{algorithm}
\usepackage{algpseudocode}

\newcommand{\R}{\mathbb{R}}

\numberwithin{equation}{section}
\newtheorem{theorem}{Theorem}[section]

\newtheorem{lemma}{Lemma}[section]
\newtheorem{prop}{Proposition}[section]

\theoremstyle{definition}

\newtheorem*{asm*}{\assumptionnumber}
\providecommand{\assumptionnumber}{}


\DeclareMathOperator*{\argmax}{\rm argmax}

\usepackage{subcaption}

\usepackage{titlesec}

\usepackage{geometry}
\usepackage{setspace}

\usepackage{tikz}
\usetikzlibrary{arrows.meta,positioning,fit,shapes.geometric,calc,decorations.pathreplacing}

\usepackage{authblk}

\renewenvironment{abstract}
 {\small
  \begin{center}
  \bfseries \abstractname\vspace{-.5em}\vspace{0pt}
  \end{center}
  \list{}{
    \setlength{\leftmargin}{2.8cm}%
    \setlength{\rightmargin}{\leftmargin}%
  }%
  \item\relax}
 {\endlist}

\title{Network Priors for Bayesian Vector Autoregressions with \\ Stochastic Volatility}

\author{
Panagiotis Andreou\footnote{Department of Mathematics, Technical University of Munich, Germany.}
\,\,and
Eric Ghysels\footnote{Department of Economics, University of North Carolina at Chapel Hill, USA.}
}

\date{December 14, 2026}

\hypersetup{pdftitle={Network Priors for Bayesian Vector Autoregressions with Stochastic Volatility},pdfauthor={Panagiotis Andreou and Eric Ghysels}}

\begin{document}
\maketitle

\begin{abstract}
    We study Bayesian vector autoregressions in which a known network regularizes lag coefficients, stochastic volatility, or both. The graph Laplacian encourages linked series to have similar lag coefficients and similar changes in log innovation variances. For fixed predictors, known constant innovation covariance, and fixed prior precisions, we bound the prediction risk of the conditional posterior mean and give a sufficient condition for graph smoothing to improve on ridge shrinkage. For stochastic volatility, we give a sufficient condition for the network to improve the expected cumulative joint log score over a diagonal model with matching marginal increment variances, even when the network covariance differs from the true increment covariance. In simulations, the coefficient prior improves estimation of the one-step conditional mean on average when lag coefficients follow the graph, and the volatility prior improves covariance forecasts on average when log-variance increments follow the graph. In real-time forecasts of payroll growth in twelve Midwest states, the state-border network earns a higher joint log score than the matched diagonal model in eight of the twelve months of 2023.
\end{abstract}

\noindent\textit{Keywords:} Graph Laplacian, shrinkage priors, multivariate stochastic volatility, prediction risk, density forecasting

\section{Introduction}
Vector autoregressions (VARs) are a workhorse for modelling the joint dynamics of macroeconomic and financial time series. Their usefulness, however, quickly runs into the curse of dimensionality. With $d$ variables and $p$ lags, a VAR has $d^2p$ lag coefficients, or $dp$ in each equation, so even a moderate system can have more predictors per equation than observations. Bayesian shrinkage has become the standard remedy, most prominently through Minnesota-type priors \citep{litterman1981techniques,litterman1986,doan1984forecasting}. The Minnesota prior distinguishes among coefficients according to the predictor, the equation, and the lag. These priors are agnostic about the structure of interdependence: they shrink every cross-variable coefficient toward zero according to generic rules based on lag length and own-versus-other effects. A network is useful when its links suggest a specific similarity across equations. For example, industries that rely on similar intermediate inputs may respond similarly to changes in the output of their common suppliers. In regional employment data, a disruption to a shared labor market may raise forecast uncertainty on both sides of a state border. The relevant network may therefore depend on whether the objective is to capture similarities in conditional means or comovement in volatility. A network that is informative about one need not be informative about the other. We use a known network to distinguish two ways in which linked series may behave similarly. Their responses to a given lagged predictor may be similar, or their innovation variances may tend to rise and fall together. We use the graph to shrink differences between corresponding lag coefficients in the first case and to model dependence between log-variance increments in the second. In our application to Midwest payroll growth, we isolate the second effect by comparing the state-border network with a diagonal model that matches each state's log-volatility innovation variance at a common precision.

Allowing volatility to change over time can improve density forecasts from Bayesian VARs \citep{primiceri2005time,clark2011}. For a joint forecast of regional payroll growth, a further question is whether unusually large forecast errors tend to occur in several states in the same month. Each state in our model has its own volatility path. Dependence between log-volatility increments allows the forecast to assign greater probability to simultaneous large shocks in neighboring states.

The coefficient prior is closely related to graph-Laplacian regularization. In linear regression, \citet{li2008network} use a network over predictors to encourage similarity among their coefficients. Our graph links response equations. For example, an edge between Illinois and Indiana shrinks the difference between their coefficients on lagged Michigan payroll growth at a given lag. In matrix terms, the graph compares entries in two rows of the same column of a lag matrix. Other work uses VARs to learn about network structure. \citet{diebold2014} use forecast-error variance decompositions to measure connectedness among series, \citet{ahelegbey2016} infer contemporaneous and lagged relationships in a structural VAR, and \citet{duan2023low} use tree structure to regularize the Granger-causality graph inferred from a VAR. In our model, the network is specified before the VAR is fitted and determines which coefficient rows are encouraged to be similar.

We use the network to specify a Gaussian prior on the lag coefficients. Let $W=(w_{ij})$ be a known symmetric matrix of nonnegative edge weights, let $D$ be its diagonal matrix of weighted degrees, and let $L=D-W$ be the graph Laplacian. Fix a predictor and a lag, and write $b_i$ for its coefficient in equation $i$. For the vector $b=(b_1,\ldots,b_d)^\top$, the Laplacian satisfies
\begin{equation}\label{identity-quadraticform_Laplacian}
    b^\top L b=\frac{1}{2}\sum_{i=1}^d\sum_{j=1}^d w_{ij}(b_i-b_j)^2.
\end{equation}
We assign $b$ a zero-mean Gaussian prior with precision $\tau L_\varepsilon$, where $L_\varepsilon=L+\varepsilon I_d$ and $\varepsilon>0$. Conditional on $\tau$, the negative log prior density equals $\tfrac{\tau}{2}(b^\top Lb+\varepsilon\|b\|_2^2)$ up to a constant independent of $b$. The first term shrinks differences between corresponding coefficients in linked equations. The second shrinks the coefficients toward zero and makes the prior proper. Applying this prior to each of the $dp$ predictor--lag combinations gives the stacked lag coefficients precision $\tau(I_{dp}\otimes L_\varepsilon)$. Estimating prior tightness from the data has precedents in hierarchical VARs \citep{giannone2015prior,chan2021minnesota} and in time-varying parameter models \citep{amirahmadi2020choosing}. Here, $W$ and $\varepsilon$ fix the relative penalties on the lag coefficients, and the posterior for $\tau$ determines their common scale.

The network has a second role when the innovation covariance varies over time. Allowing the error covariance of a vector autoregression to change over time has become standard in empirical macroeconomics. The foundational contributions are \citet{CogleySargent2005} and \citet{primiceri2005time}, who combine time-varying VAR coefficients with multivariate stochastic volatility (SV). In \citet{primiceri2005time}, the reduced-form covariance is decomposed as $\Sigma_t = A_t^{-1} H_t A_t^{-\top}$, where $A_t$ is lower triangular with random-walk free elements and $H_t = \operatorname{diag}(e^{h_{1t}},\dots,e^{h_{nt}})$ has log-volatilities following random walks. Estimation relies on Gibbs sampling, using the mixture-of-normals approximation of \citet{kim1998stochastic}, later refined by \citet{Omori2007}. \citet{DelNegroPrimiceri2015} corrected the ordering of the sampling steps in the original algorithm. \citet{KastnerFS2014} improve sampler efficiency by alternating between two parameterizations of the volatility process.

A second line of work shows that SV matters greatly for forecasting. \citet{clark2011} finds that adding SV to a BVAR with constant coefficients substantially improves real-time density forecasts. \citet{clarkravazzolo2015} compare alternative volatility specifications and find that SV generally beats homoskedastic and GARCH-type alternatives. \citet{chaneisenstat2018} use marginal likelihoods to show that time variation in volatility is usually more important than time variation in the VAR coefficients. The pandemic also raised the question of how unusually large observations should affect subsequent forecasts. \citet{lenzaprimiceri2022} allow shock variances to rise temporarily during the pandemic, while \citet{CCMM2024} augment stochastic volatility with an outlier component to distinguish short-lived spikes from persistent changes in volatility.

With a constant innovation covariance, the likelihood precision for the VAR coefficients factors as a Kronecker product. Variable-specific stochastic volatility generally removes this factorization because the covariance weights change across dates. \citet{carriero2016common} preserve the factorization by allowing a single volatility factor to scale a constant covariance matrix. \cite{carriero2019,CCCM2022} instead estimate the VAR equation by equation through a triangular factorization, which makes large BVARs with variable-specific SV and non-conjugate priors feasible. Alternative scalable approaches include the flexible Kronecker covariance of \citet{chan2020}, factor SV with global-local shrinkage priors in huge dimensions \citep{kastnerHuber2020}, and adaptive hierarchical shrinkage combined with SV \citep{huberfeldkircher2019}. \citet{koopkorobilis2013} propose forgetting-factor approximations for large time-varying parameter VARs.

\citet{huber2024bayesian} use a stochastic block model to introduce network structure into a shrinkage prior on the time-invariant component of the VAR innovation precision matrix. Their approach allows them to learn the network of contemporaneous relationships among innovations from the data and is invariant to the ordering of the variables. Our approach is complementary. We take the network as given and use it to regularize lag coefficients, model dependence between log-variance increments, or both.

Our volatility specification builds on the triangular representations used in Bayesian VARs with time-varying covariance \citep{primiceri2005time,carriero2016large}. \citet{harvey1994multivariate} model log variances as a multivariate random walk with correlated increments, and \citet{carriero2016common} compare correlated and common-factor volatility specifications in Bayesian VARs. In our model, the regularized graph Laplacian of a known network determines the precision matrix of the log-variance increments up to a scalar. We give a finite-sample sufficient condition under which this specification improves the expected cumulative joint log score over a diagonal model with the same marginal increment variances, even when the network covariance is misspecified. Conditional on the other log-variance paths, each series has a scalar Gaussian state equation. We propose its full path using a normal-mixture approximation to the observation equation and use a Metropolis--Hastings step to correct for that approximation. The sensitivity of density forecasts to variable ordering in triangular stochastic-volatility models \citep{arias2023macroeconomic} has motivated order-invariant alternatives \citep{chan2024large,huber2024bayesian}. We examine the sensitivity of our empirical results to variable ordering in Section~\ref{sec:realdata}.

Section~\ref{sec:BN-VAR_methodology} introduces the coefficient prior and derives the conditional posterior distributions for the constant-covariance model. Section~\ref{subsec:prediction_risk_bound} bounds fixed-design prediction risk and gives a sufficient condition for graph smoothing to improve on ridge shrinkage. Section~\ref{sec:SV_extension} introduces the network model for stochastic volatility, compares its expected joint log score with that of the matched diagonal model, and describes the posterior sampler. Section~\ref{sec:simulation_progress} studies fixed-design prediction risk and one-step forecast accuracy in simulations. Section~\ref{sec:realdata} evaluates real-time density forecasts of Midwest payroll growth using a network defined by shared state borders.

\paragraph{Notation.}
For a positive integer $d$, write $[d]=\{1,\ldots,d\}$. For a matrix $M$, let $M^\top$ denote its transpose, $M_{k,\cdot}$ its $k$th row, and $M_{\cdot,\ell}$ its $\ell$th column. The operator $\operatorname{vec}(M)$ stacks the columns of $M$. We write $\|M\|$ and $\|M\|_F$ for the spectral and Frobenius norms, respectively. The norms $\|M\|_1$ and $\|M\|_\infty$ are the maximum absolute column sum and maximum absolute row sum, respectively. For square $M$, $\rho(M)$ denotes its spectral radius. We write $\mathbb S_{++}^d$ for the set of $d\times d$ symmetric positive definite matrices. For symmetric matrices $H$ and $J$ of the same size, $H\succeq J$ (equivalently, $J\preceq H$) means that $H-J$ is positive semidefinite, and $H\succ J$ means that $H-J$ is positive definite. We use the notation `$\mathrm{const}$' for an additive term that does not depend on the parameter under consideration and may change from line to line.

\section{A Bayesian VAR with a Network Prior on Lag Coefficients}\label{sec:BN-VAR_methodology}
This section develops the baseline homoskedastic model. Sections~\ref{subsec:setting} and~\ref{subsec:likelihood} specify the VAR and its likelihood. Section~\ref{subsec:priors} introduces the graph-Laplacian prior on the lag coefficients, and Section~\ref{subsec:posteriors} derives the full conditional distributions used in the Gibbs sampler. Section~\ref{sec:SV_extension} extends the model to stochastic volatility.

\subsection{Setting}\label{subsec:setting}
For fixed dimension $d$ and lag order $p$, let $\{y_t\}_{t=1}^T$ be a $d\times 1$ vector time series following a VAR$(p)$ model
\begin{equation}\label{VARmodel-fixed_t}
    y_t=a_0+A_1y_{t-1}+\cdots+A_py_{t-p}+\varepsilon_t, \qquad \varepsilon_t\sim N(0,\Sigma),
\end{equation}
where $a_0\in\R^d$, $A_\ell\in\R^{d\times d}$, and $\Sigma\in\mathbb S_{++}^d$. Define $B=(a_0,A_1,\ldots,A_p)\in\mathbb R^{d\times(1+dp)}$ and $x_t=(1,y_{t-1}^\top,\ldots,y_{t-p}^\top)^\top\in\mathbb R^{1+dp}$. We condition on the initial observations $y_{1:p}$. Given $(B,\Sigma)$, the innovations $\varepsilon_{p+1},\ldots,\varepsilon_T$ are independent $N(0,\Sigma)$ vectors, and each $\varepsilon_t$ is independent of the past observations $y_{1:t-1}$. Let $T_0=T-p$ and stack responses and regressors as $Y=(y_{p+1},\ldots,y_T)^\top\in\R^{T_0\times d}$ and $X=(x_{p+1},\ldots,x_T)^\top\in\R^{T_0\times(1+dp)}$. Then, the model \eqref{VARmodel-fixed_t} can be written compactly as
\begin{equation}\label{VARmodel-compact_form}
    Y=XB^\top+E, \qquad \varepsilon=\mathrm{vec}(E)\sim N(0,\Sigma\otimes I_{T_0}).
\end{equation}
We partition $B=(a_0,\widetilde B)$, where $a_0\in\R^d$ is the intercept and $\widetilde B\in\R^{d\times dp}$ collects all lag coefficients.

\subsection{Likelihood}\label{subsec:likelihood}
Given the past observations and $(B,\Sigma)$, the response $y_t$ has distribution $N(Bx_t,\Sigma)$. The likelihood conditional on the initial observations is therefore
\begin{equation}\label{likelihood_as_a_product}
    p(y_{p+1:T}\mid y_{1:p},B,\Sigma)=\prod_{t=p+1}^{T}\varphi_d(y_t;Bx_t,\Sigma),
\end{equation}
where $\varphi_d(\,\cdot\,;\mu,\Sigma)$ denotes the $d$-variate Gaussian density. We suppress $y_{1:p}$ in the likelihood notation below. Setting $y=\operatorname{vec}(Y)$ and $\beta=\operatorname{vec}(B^\top)$, \eqref{likelihood_as_a_product} yields
\begin{equation}\label{likelihood}
    p(Y\mid B,\Sigma)\propto|\Sigma|^{-T_0/2}\exp\left(-\frac12\big(y-(I_d\otimes X)\beta\big)^\top(\Sigma^{-1}\otimes I_{T_0})\big(y-(I_d\otimes X)\beta\big)\right).
\end{equation}
To combine the likelihood with the prior, we define $b=\operatorname{vec}(B)$. In Appendix~\ref{appendix-derivations/likelihood} we derive the expression
\begin{equation}\label{log-likelihood}
    \log p(Y\mid B,\Sigma)=-\frac12\left(b^\top Q_{\mathrm{like}}(\Sigma)b-2b^\top c(\Sigma)\right)+C(Y,\Sigma),
\end{equation}
where $Q_{\mathrm{like}}(\Sigma)=(X^\top X)\otimes\Sigma^{-1}$, $c(\Sigma)=\operatorname{vec}(\Sigma^{-1}Y^\top X)$, and $C(Y,\Sigma)$ collects the terms that do not depend on $B$.

\subsection{Prior distributions}\label{subsec:priors}
Each series is a node in the network and has its own VAR equation. Fix a predictor and a lag. A Minnesota prior specifies how tightly the corresponding coefficient in each equation is shrunk toward its prior mean. Our network prior also shrinks differences between coefficients across equations. If nodes $i$ and $j$ are linked, the edge weight $w_{ij}$ determines how strongly we penalize the squared difference between their coefficients on that same predictor and lag. Two equal coefficients incur zero penalty from their shared edge, regardless of their magnitude. Thus, a link between two series expresses a prior belief that they respond similarly to a common predictor; it need not imply a strong direct lagged effect of one series on the other.

Let $W\in[0,1]^{d\times d}$ be a symmetric weighted adjacency matrix, $D=\mathrm{diag}(W\mathbf 1)$ the degree matrix, where $\mathbf 1$ denotes a vector of ones, and let $L=D-W$ be the graph--Laplacian. We use the regularized Laplacian $L_\varepsilon=L+\varepsilon I_d$, with $\varepsilon>0$, so that the Gaussian lag coefficient prior has a positive definite precision matrix. We impose the following priors on the VAR coefficients. 

For the intercept, we take $a_0\sim N(0,\kappa^{-1}I_d)$, for a given precision $\kappa>0$. For the lag coefficients, we take 
\[ \mathrm{vec}(\widetilde B)\mid\tau\sim N\Big(0,\ \tau^{-1}(I_{dp}\otimes L_\varepsilon)^{-1}\Big), \] 
where $\tau$ is a precision parameter with hyperprior $\tau\sim\mathrm{Gamma}(a_\tau,b_\tau)$, with shape $a_\tau>0$ and rate $b_\tau>0$. Therefore,
\[ p(a_0)\propto\exp\left(-\frac{\kappa}{2}a_0^\top a_0\right), \quad p(\tau)\propto\tau^{a_\tau-1}e^{-b_\tau\tau}, \]
\[ p(\widetilde B\mid\tau)\propto\tau^{d^2p/2}\exp\left(-\frac{\tau}{2}\,\mathrm{vec}(\widetilde B)^\top(I_{dp}\otimes L_\varepsilon)\,\mathrm{vec}(\widetilde B)\right)=\tau^{d^2p/2}\exp\left(-\frac{\tau}{2}\,\mathrm{tr}(\widetilde B^\top L_\varepsilon \widetilde B)\right), \]
and hence the conditional prior for $b=\operatorname{vec}(B)$ is
\begin{equation}\label{eq:coef_prior_precision}
    b\mid\tau\sim N\big(0,Q_{\mathrm{prior}}(\tau)^{-1}\big),\qquad
    Q_{\mathrm{prior}}(\tau)=\operatorname{blockdiag}\big(\kappa I_d,\tau(I_{dp}\otimes L_\varepsilon)\big).
\end{equation}
Note that
\begin{align*}
    -\frac12b^\top Q_{\mathrm{prior}}\, b&=-\frac{\kappa}{2}\, a_0^\top a_0-\frac{\tau}{2}\, \mathrm{vec}(\widetilde B)^\top (I_{dp}\otimes L_\varepsilon)\, \mathrm{vec}(\widetilde B)=-\frac{\kappa}{2}\, \|a_0\|_2^2-\frac{\tau}{2}\, \mathrm{tr}\big(\widetilde B^\top L_\varepsilon \widetilde B\big)
\end{align*}
and
\begin{align}
    \mathrm{tr}(\widetilde B^\top L_\varepsilon \widetilde B) &= \mathrm{tr}(\widetilde B^\top L \widetilde B)+\varepsilon \|\widetilde B\|_F^2=\sum_{\ell=1}^p \sum_{j=1}^d\widetilde b_{\ell,j}^\top L\, \widetilde b_{\ell,j}+\varepsilon \|\widetilde B\|_F^2 \nonumber \\[5pt] &=
    \frac12\sum_{\ell=1}^p\sum_{j=1}^d \sum_{i,k=1}^dw_{ik}\big(\widetilde B_{i,j,\ell}-\widetilde B_{k,j,\ell}\big)^2+\varepsilon\|\widetilde B\|_F^2, \label{trace_identity}
\end{align}
from \eqref{identity-quadraticform_Laplacian}, where $\widetilde{B}_{i,j,\ell}$ denotes the $(i,j)$-entry of the lag-$\ell$ coefficient matrix $A_\ell$. The identity \eqref{trace_identity} provides the main motivation for our particular choice of the graph--Laplacian prior. The Laplacian term induces a penalty on the squared differences between VAR coefficients associated with neighboring units, as defined by the weighted adjacency matrix $W$. Thus, the prior shrinks differences in VAR coefficients across neighboring units.

For the innovation covariance, we take $\Sigma\sim\mathcal{IW}(\nu_0,S_0)$, with $S_0\in\mathbb S_{++}^d$ and $\nu_0>d-1$. Section~\ref{sec:SV_extension} replaces the inverse-Wishart prior on the constant covariance matrix $\Sigma$ with a stochastic-volatility specification.

\subsection{Posterior distributions}\label{subsec:posteriors}
Under the prior distributions specified in Section~\ref{subsec:priors}, we provide the corresponding posterior distributions in the following result. Its proof is presented in Appendix~\ref{appendix-Proofs_technical_results}.

\begin{prop}\label{prop:conditional_posteriors}
    Under the model \eqref{VARmodel-compact_form} and the priors in Section~\ref{subsec:priors},
    
    (i) With $c(\Sigma)=\operatorname{vec}(\Sigma^{-1}Y^\top X)$, the conditional posterior of $b=\operatorname{vec}(B)$ is
    \begin{equation}\label{posterior_b}
        b\mid Y,\Sigma,\tau\sim N\big(Q_{\mathrm{post}}^{-1}c(\Sigma),\,Q_{\mathrm{post}}^{-1}\big),\qquad Q_{\mathrm{post}}=Q_{\mathrm{like}}(\Sigma)+Q_{\mathrm{prior}}(\tau).
    \end{equation}
    
    (ii) The conditional posterior of $\Sigma$ is
    \begin{equation}\label{posterior_Sigma}
        \Sigma\mid B,Y\sim\mathcal{IW}\big(\nu_0+T_0,\ S_0+E^\top E\big).
    \end{equation}
    
    (iii) The conditional posterior of $\tau$ is
    \begin{equation}\label{posterior_tau}
        \tau\mid\widetilde{B}\sim\mathrm{Gamma}\left(a_\tau+\frac{d^2p}{2},\ b_\tau+\frac12\,\mathrm{tr}(\widetilde B^\top L_\varepsilon \widetilde B)\right).
    \end{equation}
\end{prop}

Algorithm~\ref{alg:gibbs_graph_bvar} gives the Gibbs sampler for the homoskedastic model by cycling through the full conditional distributions in Proposition~\ref{prop:conditional_posteriors}.

\begin{algorithm}[!htbp]
\caption{Gibbs updates for the homoskedastic VAR with a network prior}
\label{alg:gibbs_graph_bvar}
\begin{algorithmic}[1]
\State Initialize $\Sigma^{(0)}\in\mathbb S_{++}^d$ and $\tau^{(0)}>0$.
\For{$n=1,\ldots,N$}
    \State \textit{Coefficients.} Set $Q_{\mathrm{post}}=Q_{\mathrm{like}}(\Sigma^{(n-1)})+Q_{\mathrm{prior}}(\tau^{(n-1)})$ and $c=c(\Sigma^{(n-1)})$. Draw $\operatorname{vec}(B^{(n)})\sim N(Q_{\mathrm{post}}^{-1}c,Q_{\mathrm{post}}^{-1})$.
    \State \textit{Covariance.} Set $E^{(n)}=Y-X(B^{(n)})^\top$ and draw $\Sigma^{(n)}\sim\mathcal{IW}\big(\nu_0+T_0,S_0+(E^{(n)})^\top E^{(n)}\big)$.
    \State \textit{Lag-coefficient precision.} Let $\widetilde B^{(n)}$ contain all columns of $B^{(n)}$ except the intercept column and set $S_B^{(n)}=\operatorname{tr}\big((\widetilde B^{(n)})^\top L_\varepsilon\widetilde B^{(n)}\big)$. Draw $\tau^{(n)}\sim\mathrm{Gamma}\big(a_\tau+d^2p/2,b_\tau+S_B^{(n)}/2\big)$.
\EndFor
\State Discard $N_0$ burn-in iterations and retain every $s$th subsequent draw, with $s=1$ retaining all post-burn-in draws.
\end{algorithmic}
\end{algorithm}

The coefficient update also has a generalized least squares (GLS) interpretation. For fixed $(\Sigma,\tau)$, the mean of the Gaussian conditional posterior in \eqref{posterior_b} minimizes a GLS objective with penalties on the intercept and the lag coefficients. The following result makes the penalties explicit and identifies the estimator as both the conditional posterior mean and mode. Its proof is given in Appendix~\ref{appendix-Proofs_technical_results}.

\begin{prop}\label{prop:gls_characterization}
    Fix $\Sigma\in\mathbb S_{++}^d$ and $\tau>0$. Define the penalized GLS objective
    \begin{equation}\label{eq:pen_gls_objective}
        \mathcal L(B;\Sigma,\tau)=\mathrm{tr}\Big((Y-XB^\top)\Sigma^{-1}(Y-XB^\top)^\top\Big)+\kappa\|a_0\|_2^2+\tau\,\mathrm{tr}\big(\widetilde B^\top L_\varepsilon \widetilde B\big).
    \end{equation}
    Then, $\mathcal L(\cdot;\Sigma,\tau)$ is strictly convex in $B$ and has a unique minimizer $\widehat B(\Sigma,\tau)$ that satisfies
    \[ \mathrm{vec}\big(\widehat B(\Sigma,\tau)\big)=\mathbb E[b\mid Y,\Sigma,\tau]=\argmax_b p(b\mid Y,\Sigma,\tau). \]
\end{prop}

\section{Fixed-design prediction risk under graph-Laplacian shrinkage}\label{subsec:prediction_risk_bound}

\subsection{Prediction risk of the conditional posterior mean}
We study how graph shrinkage affects estimation of the conditional mean at a given set of predictor values. We use a fixed-design Gaussian regression so that the design, innovation covariance, and prior precisions are held fixed while the regression errors vary. Specifically, let $B_0$ denote the true coefficient matrix and consider the Gaussian regression
\begin{equation}\label{eq:fixed_design_experiment}
    Y=XB_0^\top+E,\qquad \operatorname{vec}(E)\sim N(0,\Sigma\otimes I_{T_0}),
\end{equation}
where $X\in\mathbb R^{T_0\times(1+dp)}$ is deterministic. We first bound the risk of the conditional posterior mean. We then compare its risk under a graph penalty with its risk under isotropic shrinkage, in order to study how adding the graph penalty changes squared bias and variance.

The loss measures error in estimating the mean $XB_0^\top$ at the design points in $X$. For a matrix $D\in\mathbb R^{d\times(1+dp)}$, define
\begin{equation}\label{eq:prediction_norm_vectorized}
    \|D\|_{\mathrm{pred},\Sigma}^2
    =\operatorname{tr}\big((XD^\top)\Sigma^{-1}(XD^\top)^\top\big)
    =\operatorname{vec}(D)^\top Q_{\mathrm{like}}(\Sigma)\operatorname{vec}(D),
\end{equation}
where $Q_{\mathrm{like}}(\Sigma)=(X^\top X)\otimes\Sigma^{-1}$. The second equality follows by writing the trace as $\operatorname{tr}(D^\top\Sigma^{-1}D X^\top X)$ and using $\operatorname{vec}(\Sigma^{-1}D X^\top X)=Q_{\mathrm{like}}(\Sigma)\operatorname{vec}(D)$. The risk is the expectation of this loss over $E$, with $D=\widehat B(\Sigma,\tau)-B_0$. In a VAR, the lag vectors are random, and a one-step forecast is evaluated at a new lag vector from the same trajectory. The simulations in Section~\ref{sec:simulation_progress} examine forecast performance in that setting.

\begin{prop}\label{prop:pred_risk_bias_variance}
    Let $b_0=\operatorname{vec}(B_0)$, fix $\Sigma\in\mathbb S_{++}^d$ and $\tau>0$, and let $\widehat B(\Sigma,\tau)$ be the conditional posterior mean, with $\operatorname{vec}(\widehat B(\Sigma,\tau))=Q_{\mathrm{post}}(\Sigma,\tau)^{-1}c(\Sigma)$. Then,
    \begin{align}\label{eq:pred_risk_bound}
        \mathbb E\left[\big\|\widehat B(\Sigma,\tau)-B_0\big\|_{\mathrm{pred},\Sigma}^2\right]
        &\leq \big\|Q_{\mathrm{like}}(\Sigma)^{1/2}Q_{\mathrm{post}}(\Sigma,\tau)^{-1}Q_{\mathrm{prior}}(\tau)b_0\big\|_2^2 \nonumber\\
        &\hspace{29mm}+\operatorname{tr}\big(Q_{\mathrm{like}}(\Sigma)Q_{\mathrm{post}}(\Sigma,\tau)^{-1}\big).
    \end{align}
\end{prop}

The first term on the right-hand side of \eqref{eq:pred_risk_bound} is the squared prediction bias induced by shrinkage. The trace term bounds the variance contribution from the regression errors. Appendix~\ref{appendix-Proofs_technical_results} gives the exact bias--variance decomposition in the proof of Proposition~\ref{prop:pred_risk_bias_variance}.

\subsection{Risk comparison with ridge shrinkage}
We now compare the graph prior with ridge at a common ridge precision. Consider \eqref{eq:fixed_design_experiment} without an intercept and with $\Sigma=\sigma^2I_d$. Write $q=dp$, so $X\in\mathbb R^{T_0\times q}$ and $B_0\in\mathbb R^{d\times q}$. We compare two zero-mean Gaussian priors on $\operatorname{vec}(B)$ with precision matrices
\[ Q_G=I_q\otimes(\tau_0 I_d+\tau_G L),\qquad Q_{\mathrm{iso}}=\tau_0 I_{dq},\qquad \tau_0>0,\quad \tau_G\geq 0. \]
Both priors use the same ridge precision $\tau_0$. Setting $\tau_G=0$ gives the isotropic ridge prior, while $\tau_0=\tau\varepsilon$ and $\tau_G=\tau$ recover the lag-coefficient prior of Section~\ref{subsec:priors}. By \eqref{posterior_b}, the conditional posterior means satisfy
\[ \operatorname{vec}(\widehat B_m)=\big(Q_{\mathrm{like}}(\Sigma)+Q_m\big)^{-1}c(\Sigma),\qquad m\in\{G,\mathrm{iso}\}. \]
Their fixed-design prediction risks are
\[ R_G=\mathbb E\big[\|\widehat B_G-B_0\|_{\mathrm{pred},\sigma^2I_d}^2\big],\qquad R_{\mathrm{iso}}=\mathbb E\big[\|\widehat B_{\mathrm{iso}}-B_0\|_{\mathrm{pred},\sigma^2I_d}^2\big]. \]
Write $\sigma^{-2}X^\top X=V\operatorname{diag}(a_1,\ldots,a_q)V^\top$, $L=U\operatorname{diag}(\lambda_1,\ldots,\lambda_d)U^\top$, and let $u_j$ and $v_k$ denote the corresponding $j$th and $k$th columns of $U$ and $V$, respectively. A unit change in the predictor vector along $v_k$ changes the mean response by $B_0v_k$, whose component along the graph direction $u_j$ is $\theta_{jk}=u_j^\top B_0v_k$.

\begin{theorem}\label{thm:graph_spectral_risk_comparison}
    Put $p_j=\tau_0+\tau_G\lambda_j$, $s_{jk}=\frac{a_k}{a_k+p_j}$, and $s_{0k}=\frac{a_k}{a_k+\tau_0}$. Then,
    \begin{equation}\label{eq:graph_spectral_exact_risk}
        R_G=\sum_{j=1}^d\sum_{k=1}^q\left(a_k(1-s_{jk})^2\theta_{jk}^2+s_{jk}^2\right),\quad R_{\mathrm{iso}}=\sum_{j=1}^d\sum_{k=1}^q\left(a_k(1-s_{0k})^2\theta_{jk}^2+s_{0k}^2\right)
    \end{equation}
    For $\tau_G>0$,
    \begin{equation}\label{eq:graph_vs_isotropic_risk_bound}
        R_G-R_{\mathrm{iso}}\leq\frac{8\tau_G}{27}\operatorname{tr}(B_0^\top LB_0)-\sum_{j=1}^d\sum_{k=1}^q\big(s_{0k}^2-s_{jk}^2\big).
    \end{equation}
\end{theorem}

In \eqref{eq:graph_spectral_exact_risk}, $a_k(1-s_{jk})^2\theta_{jk}^2$ is the squared prediction bias in direction $(j,k)$ and $s_{jk}^2$ is its variance contribution. At a common ridge precision, adding the graph penalty reduces the total variance by $\sum_{j,k}(s_{0k}^2-s_{jk}^2)$. By \eqref{eq:graph_vs_isotropic_risk_bound}, this reduction exceeds the increase in squared bias whenever
\begin{equation}\label{eq:graph_smoothness_dominance_condition}
    \frac{8\tau_G}{27}\operatorname{tr}(B_0^\top LB_0)<\sum_{j=1}^d\sum_{k=1}^q(s_{0k}^2-s_{jk}^2).
\end{equation}
The condition concerns the agreement between neighboring coefficient rows for a given network. Stronger connections alone do not guarantee lower risk. The trace on the left measures the weighted sum of squared differences between these rows. In the twelve-node cycle experiment of Section~\ref{sec:simulation_progress}, the variance saving relative to unit-precision ridge is $55.01$ and $\tau_G=8$. Thus, \eqref{eq:graph_smoothness_dominance_condition} guarantees lower risk than unit-precision ridge when $\operatorname{tr}(B_0^\top LB_0)$ is below approximately $23.21$. On the same graph, this quantity equals $0$, $2.41$, $18.99$, and $36$ for the identical, smooth, unstructured, and alternating coefficient patterns, respectively. The condition holds for the first three patterns and leaves the risk ordering open for the fourth. The threshold is specific to the design, noise variance, graph, and prior precisions. Assessing the condition also requires knowing the true coefficients. The proof is in Appendix~\ref{appendix-Proofs_technical_results}.

\section{Stochastic Volatility with a Network Prior on Log-Variance Increments}\label{sec:SV_extension}
The coefficient prior in Section~\ref{subsec:priors} encourages linked units to respond similarly to a given lagged predictor. We now introduce a second prior that favors similar changes in the log-variances of orthogonalized innovations associated with linked units. The network can enter either prior or both.

\subsection{Model specification}
We write the VAR model \eqref{VARmodel-compact_form} as $y_t=Bx_t+\varepsilon_t$ and condition on the first $p$ observations. Following the triangular stochastic-volatility specification of \citet{carriero2016large}, let $\varepsilon_t=A^{-1}\Lambda_t^{1/2}z_t$, where $\Lambda_t=\operatorname{diag}(e^{h_{1,t}},\ldots,e^{h_{d,t}})$ and $z_t\stackrel{\mathrm{iid}}{\sim}N(0,I_d)$. Here, $A$ is a time-invariant lower triangular matrix with unit diagonal. Thus, $h_{j,t}$ is the log-variance of the $j$th orthogonalized innovation, the $j$th element of $A\varepsilon_t$. For the observed series, the conditional innovation covariance is $\Sigma_t=A^{-1}\Lambda_t A^{-\top}$. The triangular decomposition depends on the ordering of the series. We use the same ordering across competing specifications and examine the sensitivity of the forecast comparisons to alternative orderings in Section~\ref{sec:realdata}.

Write $L_B$ for the matrix in the lag coefficient prior and $L_h$ for the matrix in the volatility innovation precision. In the full network model, $L_B=L_h=L_\varepsilon=D-W+\varepsilon I_d$. For $h_t=(h_{1,t},\ldots,h_{d,t})^\top$, the state equation is
\begin{equation}\label{eq:network_RW}
    h_t=h_{t-1}+e_t,\qquad
    e_t\mid\tau_h\stackrel{\mathrm{iid}}{\sim}
    N\left(0,(\tau_h L_h)^{-1}\right),\qquad t=p+1,\ldots,T.
\end{equation}
The state innovation sequence $(e_t)$ is independent of the observation shock sequence $(z_t)$.
To see how the network enters, write $\Delta h_t=h_t-h_{t-1}$. Under $L_h=L_\varepsilon$, the quadratic form in the innovation density is
\[ \Delta h_t^\top L_\varepsilon\Delta h_t=\sum_{i<j}w_{ij}(\Delta h_{i,t}-\Delta h_{j,t})^2+\varepsilon\sum_{j=1}^d(\Delta h_{j,t})^2. \]
A larger edge weight therefore imposes a larger penalty on differences between the two log-variance changes. In the Cholesky SV specification of \citet[Section~2.2]{chan2023comparing}, the log volatilities have independent innovations across series. The triangular matrix $A$ can still induce contemporaneous dependence between the VAR errors. In \eqref{eq:network_RW}, the graph specifies which log-variance changes are conditionally dependent given the others and $\tau_h$. An unrestricted covariance matrix for these innovations would involve $d(d+1)/2$ distinct parameters. Given $W$ and $\varepsilon$, our specification allows for correlated innovations with a single unknown parameter governing their overall scale. The graph determines their correlation structure and relative marginal variances.

We retain the coefficient and precision priors of Section~\ref{subsec:priors}, using $L_B$ in the lag block. For the free elements $a_j=(A_{j,1},\ldots,A_{j,j-1})^\top$ of row $j$, we take 
\begin{equation}\label{eq:prior_A}
    a_j\sim N(0,\alpha_A I_{j-1}),\qquad j=2,\ldots,d,
\end{equation}
independently across rows, with $\alpha_A>0$. We take $h_p\sim N(0,s_{h,0}^2 I_d)$ independently of the precision
\begin{equation}\label{eq:tauh_prior}
    \tau_h\sim\operatorname{Gamma}(a_h,b_h),
\end{equation}
for fixed $s_{h,0}^2,a_h,b_h>0$.

\subsection{Joint density forecasts under network and matched diagonal volatility models}
In Section~\ref{sec:realdata}, we ask whether dependence between neighboring states' log-volatility increments improves joint density forecasts of payroll growth. To isolate the role of this dependence, fix $B$, $A$, and $\tau_h$. The network model uses the covariance matrix $C_G=(\tau_h L_h)^{-1}$, and the matched diagonal model uses $C_D=\operatorname{diag}((C_G)_{11},\ldots,(C_G)_{dd})$. As in \citet{clark2011}, the diagonal model has independent log-volatility innovations across series. We choose the diagonal entries of $C_D$ to match the variance of each series' log-volatility increment under the network model.

\begin{lemma}\label{lem:sv_squared_innovations}
    Fix the current state $h_t$, let $u_{t+1}=A\varepsilon_{t+1}$, and write $v_j=\exp\{h_{j,t}+(C_G)_{jj}/2\}$. For model $m\in\{G,D\}$,
    \[ \operatorname{Var}_m(\varepsilon_{t+1}\mid h_t)=A^{-1}\operatorname{diag}(v_1,\ldots,v_d)A^{-\top}. \]
    For $i\ne j$,
    \begin{equation}\label{lem:sv_squared_innovations:cov_identity}
        \operatorname{Cov}_m(u_{i,t+1}^2,u_{j,t+1}^2\mid h_t)=v_i v_j\big(\exp\{(C_m)_{ij}\}-1\big).
    \end{equation}
\end{lemma}

The two forecasts thus agree on the one-step innovation covariance at a common $h_t$. The squared orthogonalized innovations have zero covariance under the matched diagonal model and positive covariance under the network model for each pair with $(C_G)_{ij}>0$. A related moment calculation for powers of observations in a spatial stochastic-volatility model appears in \citet{otto2023dynamic}. The proof of Lemma~\ref{lem:sv_squared_innovations} is in Appendix~\ref{appendix-Proofs_technical_results}.

Given only the observed history, each model averages over its own predictive distribution of the volatility state. For this comparison, condition on $y_{1:p}$ and suppose the true model and both forecasting models share $B$, $A$, and the initial law of $h_p$. Under the true model, the increments in \eqref{eq:network_RW} are independent $N(0,C_*)$ vectors, where $C_*$ is positive definite and may differ from $C_G$. For $m\in\{G,D\}$, let $\Pi_{m,t-1|t-1}$ denote the conditional distribution of $h_{t-1}$ given $y_{1:t-1}$ under model $m$. Since $(h_t\mid h_{t-1}=s)\sim N(s,C_m)$, the predictive distribution $\Pi_{m,t|t-1}$ of $h_t$ has density
\[ \pi_{m,t|t-1}(h)=\int_{\mathbb R^d}\varphi_d(h;s,C_m)\,\Pi_{m,t-1|t-1}(ds), \]
where the network model uses $C_G$ and the matched diagonal model uses $C_D$. The one-step predictive density of $y_t$ is therefore
\[ p_m(y_t\mid y_{1:t-1})=\int_{\mathbb R^d}\varphi_d\left(y_t;Bx_t,A^{-1}\Lambda(h)A^{-\top}\right)\pi_{m,t|t-1}(h)\,dh, \]
with $\Lambda(h)=\operatorname{diag}(e^{h_1},\ldots,e^{h_d})$.
At each fixed $h$, the two models use the same Gaussian observation density. They differ in the probabilities they assign to configurations of the log variances, such as two log variances being high together.

We define the expected cumulative log-score gain from using the network as 
\begin{equation}\label{eq:sv_score_definition}
    \mathcal G_{T_0}=\mathbb E_*\left[\sum_{t=p+1}^T\log\frac{p_G(y_t\mid y_{1:t-1})}{p_D(y_t\mid y_{1:t-1})}\right],\qquad T_0=T-p,
\end{equation}
where $\mathbb E_*$ denotes expectation under the true model. To interpret the gain, fix a history $y_{1:t-1}$ and write $p_{m,t}=p_m(\,\cdot\mid y_{1:t-1})$, for $m\in\{*,G,D\}$. Taking expectation under the true one-step density $p_{*,t}$ gives
\[ \mathbb E_*\left[\left.\log\frac{p_{G,t}(y_t)}{p_{D,t}(y_t)}\,\right|\,y_{1:t-1}\right]=\mathrm{KL}(p_{*,t}\|p_{D,t})-\mathrm{KL}(p_{*,t}\|p_{G,t}). \]
Thus, $\mathcal G_{T_0}/T_0$ measures the average reduction in KL divergence from the true joint predictive density when using the network, averaging over forecast dates and histories generated by the true model.

To bound the score gain using a quantity observable at fixed $A$ and $B$, let $u_t=A(y_t-Bx_t)$ and define $W_{j,t}=\log u_{j,t}^2-\log u_{j,t-1}^2$, for $t=p+2,\ldots,T$. Since $u_{j,t}=\exp(h_{j,t}/2)z_{j,t}$, taking log squares and differencing gives
\[ W_{j,t}=e_{j,t}+r_{j,t},\qquad r_{j,t}=\log z_{j,t}^2-\log z_{j,t-1}^2. \]
The vector $r_t$ is independent of $e_t$ and has independent coordinates. It follows that $\operatorname{Cov}_*(W_{i,t},W_{j,t})=(C_*)_{ij}$ for $i\ne j$.

Let $F_*$ denote the joint law of $W_t=(W_{1,t},\ldots,W_{d,t})^\top$ under the true model and let $F_{*,j}$ denote its $j$th marginal. Define
\[ \mathcal I_*=\mathrm{KL}\left(F_*\,\middle\|\,\bigotimes_{j=1}^d F_{*,j}\right),\qquad\mathcal K_G=\mathrm{KL}\left(N(0,C_*)\,\middle\|\,N(0,C_G)\right). \]
The first quantity is the expected log-score loss on one vector $W_t$ from using the product of its true marginal densities in place of its joint density. The second is the expected log-score loss on one latent increment from using the proposed Gaussian density in place of the true one. For the Gaussian increment laws, we have the closed formula
\[ \mathcal K_G=\frac12\left(\operatorname{tr}(C_G^{-1}C_*)-d+\log\frac{\det C_G}{\det C_*}\right). \]
The following result gives a sufficient condition for the network model to improve the expected cumulative joint log score even when $C_G$ differs from $C_*$.

\begin{theorem}\label{thm:sv_log_score_gain}
    Condition on $y_{1:p}$. Suppose the true model and the two forecasting models share fixed $B$ and $A$, the initial law of $h_p$, and the Gaussian observation equation. Let their volatility increments follow \eqref{eq:network_RW} with covariance matrices $C_*$, $C_G$, and $C_D$, respectively. Then,
    \begin{equation}\label{eq:sv_log_score_gain}
        \mathcal G_{T_0}\geq \lfloor T_0/2\rfloor\,\mathcal I_*-T_0\mathcal K_G.
    \end{equation}
    Moreover, $\mathcal I_*>0$ whenever $C_*$ has a nonzero off-diagonal entry.
\end{theorem}

For even $T_0$, the bound in \eqref{eq:sv_log_score_gain} guarantees a higher expected cumulative joint log score for the network model whenever $\mathcal K_G<\mathcal I_*/2$. Averaged over forecast dates, the diagonal model's expected log-score loss relative to the true predictive density is at least $\mathcal I_*/2$, while the network model's corresponding loss is at most $\mathcal K_G$. The proof is in Appendix~\ref{appendix-Proofs_technical_results}. In Section~\ref{sec:realdata}, we evaluate the same network and matched diagonal specifications with parameters estimated separately at each forecast origin.

\subsection{Posterior computation}
Let $H=(h_p,\ldots,h_T)$. Conditional on the initial observations and $H$, the likelihood of $y_{p+1},\ldots,y_T$ follows from the orthogonalized residuals $u_t=A(y_t-Bx_t)=\Lambda_t^{1/2}z_t$. Their coordinates are conditionally independent with $u_{j,t}\mid h_{j,t}\sim N(0,e^{h_{j,t}})$. With the past observations fixed, the map $y_t\mapsto u_t=A(y_t-Bx_t)$ has Jacobian determinant $\det A=1$. Hence, the conditional density of $y_t$ is
\[ p(y_t\mid y_{1:t-1},B,A,H)=f_{u_t\mid H}\bigl(A(y_t-Bx_t)\bigr)=\prod_{j=1}^d \frac{1}{\sqrt{2\pi e^{h_{j,t}}}}e^{-u_{j,t}^2/(2e^{h_{j,t}})}. \]
Taking logs and summing over $t=p+1,\ldots,T$ gives, up to an additive constant,
\begin{equation}\label{eq:sv_exact_loglik}
    \ell(B,A,H)=-\frac12\sum_{t=p+1}^T\sum_{j=1}^d\left(h_{j,t}+u_{j,t}^2e^{-h_{j,t}}\right).
\end{equation}
Conditional on $A,H,\tau$, the VAR coefficients have a joint Gaussian full conditional. Conditional on $B$ and $H$, the vectors $a_2,\ldots,a_d$ are independent under the posterior, and each has a Gaussian distribution obtained by weighted regression. Algorithm~\ref{alg:sv_network_mwg} presents a Metropolis-within-Gibbs sampler used here. All related technical derivations are presented in Appendix~\ref{app:sv_sampler_details}.

\begin{algorithm}[!htbp]
\caption{Metropolis-within-Gibbs sampler for the network VAR with stochastic volatility}
\label{alg:sv_network_mwg}
\begin{algorithmic}[1]
\State Initialize $B,A,H,\tau,\tau_h$ with $A$ unit lower triangular and $\tau,\tau_h>0$.
\For{each MCMC iteration}
    \State Draw $\operatorname{vec}(B)$ from its joint Gaussian conditional.
    \State Draw the free elements of each row of $A$ by weighted Gaussian regression.
    \State Compute $u_t=A(y_t-Bx_t)$ for $t=p+1,\ldots,T$.
    \For{$j=1,\ldots,d$}
        \State Given the current other paths, propose $h_{j,p:T}$ by forward filtering and backward sampling.
        \State Accept the proposed path with probability \eqref{eq:sv_node_acceptance}. On rejection, retain the current path.
    \EndFor
    \State Draw $\tau_h$ given $H$ from \eqref{eq:tauh_posterior}.
    \State Update $\log\tau_h$ at fixed rescaled paths by slice sampling, then reconstruct $H$.
    \State Draw the coefficient precision $\tau$ given $\widetilde B$.
\EndFor
\end{algorithmic}
\end{algorithm}

\FloatBarrier
\section{Simulation study}\label{sec:simulation_progress}

\subsection{Coefficient smoothness and fixed-design prediction risk}
We illustrate the fixed-design risk calculation in Section~\ref{subsec:prediction_risk_bound} using twelve regressions with a common set of predictors. At each of $T_0=48$ design points $x_i\in\mathbb R^{12}$, the response at node $j$ is $Y_{ij}=x_i^\top b_j+E_{ij}$, where $b_j^\top$ is row $j$ of $B_0$ and the errors are independent standard Gaussian variables. We construct the predictor matrix $X$ once and use it throughout the experiment. Its columns are orthogonal, with squared lengths equally spaced from $0.2T_0$ to $1.8T_0$. An undirected cycle links the twelve response nodes. We fix $\|B_0\|_F=3$ and vary how its coefficient vectors are arranged around the cycle: they are identical, vary smoothly, are unstructured, or alternate in sign. For the smooth pattern, row $j$ is proportional to $\cos(\theta_j)u^\top+\sin(\theta_j)v^\top$, where $\theta_j=2\pi(j-1)/12$ and $u,v\in\mathbb R^{12}$ are two fixed draws from $N(0,I_{12})$. For each pattern and prior, we use \eqref{eq:graph_spectral_exact_risk} to compute the expected total squared error in estimating the mean responses at the 48 design points.

Table~\ref{tab:sim_fixed_risk} compares three priors. For each predictor, the graph prior uses the precision matrix $I_{12}+8L$ across response nodes, where $L$ is the cycle Laplacian. The two ridge priors use unit precision and a precision chosen to match the graph prior's average marginal variance, respectively. The graph prior has the lowest risk when neighboring rows are identical or vary smoothly. For the smooth pattern, it reduces risk by 27\% relative to variance-matched ridge, from $112.75$ to $82.34$. The two priors give nearly identical risks for unstructured rows. When neighboring rows alternate in sign, smoothing raises risk from $111.70$ to $144.94$.

\begin{table}[!htbp]
    \centering
    \begin{tabular}{lrrr}
        \hline
        \noalign{\vskip 3pt}
        True coefficient pattern & Graph prior & \shortstack[r]{Ridge\\(unit precision)} & \shortstack[r]{Ridge\\(matched variance)} \\
        \hline
        Identical               & \textbf{80.70} & 135.71 & 111.70 \\
        Smooth around the cycle & \textbf{82.34} & 135.78 & 112.75 \\
        Unstructured            & 113.86 & 135.82 & \textbf{113.55} \\
        Alternating signs       & 144.94 & 135.71 & \textbf{111.70} \\
        \hline
    \end{tabular}
    \caption{Fixed-design prediction risks. Bold entries indicate the lowest risk in each row.}
    \label{tab:sim_fixed_risk}
\end{table}

To illustrate how the bias--variance trade-off changes as the number of equations and predictors increases, consider a separate fixed-design experiment with $d\in\{6,12,24\}$, $T_0=48$, and $X^\top X=48I_d$. We retain the cycle graph, unit error variance, and prior precisions $\tau_0=1$ and $\tau_G=8$. We fix the squared norm of each coefficient row at $3/4$, so the signal strength per equation stays constant as the number of predictors increases. For identical rows, \eqref{eq:graph_spectral_exact_risk} gives a graph-to-unit-ridge risk ratio of approximately $0.625$ at all three dimensions. Relative to variance-matched ridge, the corresponding ratios are $0.68$, $0.72$, and $0.74$, respectively. When successive rows alternate between $b$ and $-b$, the graph-to-unit-ridge risk ratios are $1.66$, $1.14$, and $0.88$, respectively. Relative to unit ridge, the additional squared prediction bias per equation for alternating rows stays at $5.96$, while the variance saving per equation rises from $2.16$ to $8.66$. For every even $d$, the vector $(1,-1,\ldots,1,-1)^\top$ is an eigenvector of the cycle Laplacian with eigenvalue $4$. Since the coefficient row norm is fixed, the additional squared bias per equation is therefore constant. The variance saving accumulates over an increasing number of predictors. Against variance-matched ridge, the corresponding risk ratios are $1.81$, $1.31$, and $1.04$. Although prediction risk per equation increases with dimension for both the graph prior and unit ridge, the relative advantage of graph shrinkage remains approximately constant for identical rows. For alternating rows, the growing variance saving eventually outweighs the additional squared bias. At $d=24$, the graph prior improves on unit ridge but still has higher risk than variance-matched ridge.

This calculation concerns fixed-design prediction risk for the conditional mean. Forecast performance in a dynamic VAR also depends on the distribution of the lagged predictors and the estimation of the innovation covariance.

\FloatBarrier
\subsection{One-step forecasts in a VAR with stochastic volatility}
We generate 50 datasets per regime from a VAR(1) with $d=8$ series and $T_0=96$ transitions. Starting from $y_0=h_0=0$, we generate $h_t=h_{t-1}+e_t$ and
\[ y_t=F_0y_{t-1}+A_0^{-1}\operatorname{diag}\{\exp(h_t/2)\}z_t, \]
where $e_t\sim N(0,0.015C_h)$ and $z_t\sim N(0,I_d)$ are independent across time and of each other. The matrix $A_0$ has ones on the diagonal, $-0.20$ on the first subdiagonal, and zeros elsewhere. We draw the columns of $F_0$ independently from $N(0,C_B)$ and then rescale $F_0$ to have Frobenius norm $0.90$.

Let $L$ be the Laplacian of the eight-node cycle and let $K$ be $L+0.2I_d$ scaled so that $\operatorname{tr}(K^{-1})/d=1$. We vary $C_B$ and $C_h$ independently between $I_d$ and $K^{-1}$. This gives four regimes in which the graph governs neither component, the lag coefficients only, the log-volatility increments only, or both. On each dataset, we fit four corresponding specifications with prior matrices $(L_B,L_h)$ equal to $(I_d,I_d)$, $(K,I_d)$, $(I_d,K)$, or $(K,K)$, respectively.

At the final observed lag $y_{T_0}$, the true one-step location is $F_0y_{T_0}$. We measure location error by the mean squared difference across series between this target and the fitted VAR location. For covariance, the target is the true one-step covariance conditional on $h_{T_0}$ and the generating parameters, averaging over the next log-volatility innovation. We compare it with the covariance obtained by plugging the posterior means of $A$, $h_{T_0}$, and $\tau_h$ into the corresponding conditional covariance formula. Writing $S_*$ for the true one-step covariance and $\widehat S$ for the fitted covariance, we measure covariance forecast error by $\frac{1}{d}(\operatorname{tr}(\widehat S^{-1}S_*)-\log\det(\widehat S^{-1}S_*)-d)$.

Table~\ref{tab:sim_sv_paired} reports two comparisons with matched ridge. The coefficient-only model has lower average mean forecast loss in both regimes where the lag coefficients follow the graph, although the Monte Carlo interval includes zero when both components follow the graph. The volatility-only model has lower average covariance forecast loss in both regimes where the log-variance increments follow the graph, with both intervals below zero. For each comparison, average loss is higher than under matched ridge in the two regimes where the corresponding component lacks graph structure.

\begin{table}[!htbp]
    \centering
    \small
    \begin{tabular}{lcc}
        \hline
        Graph structure in & Coefficient-only model & Volatility-only model \\
        simulated data & Mean forecast loss & Covariance forecast loss \\
        \hline
        Neither component          & $\phantom{-}0.0050\;[-0.0012,\,0.0113]$ & $\phantom{-}0.0111\;[-0.0010,\,0.0232]$ \\
        Lag coefficients only      & $-0.0189\;[-0.0333,\,-0.0044]$ & $\phantom{-}0.0106\;[0.0049,\,0.0163]$ \\
        Volatility increments only & $\phantom{-}0.0140\;[0.0053,\,0.0227]$ & $-0.0175\;[-0.0260,\,-0.0090]$ \\
        Both components            & $-0.0184\;[-0.0375,\,0.0007]$ & $-0.0225\;[-0.0387,\,-0.0063]$ \\
        \hline
    \end{tabular}
    \caption{One-step forecast loss relative to matched ridge. Entries are average paired differences (network model minus ridge) across 50 datasets, with pointwise 95\% Monte Carlo intervals in brackets. Negative values favor the network model.}
    \label{tab:sim_sv_paired}
\end{table}

\FloatBarrier
\section{Real-time density forecasts of Midwest payroll growth}\label{sec:realdata}

When the Bureau of Labor Statistics (BLS) releases a month's state payroll figures, how well can we forecast the joint distribution of payroll growth across states for the following month? Previous work finds that allowing volatility to vary over time improves real-time density forecasts from Bayesian VARs \citep{clark2011,clarkravazzolo2015}. We revisit this finding for twelve Midwest states using the employment histories available at each release date. We compare four specifications: a constant-covariance VAR and three VARs with stochastic volatility (SV). Comparing independent SV with constant covariance measures the forecasting gain from allowing volatility to vary over time. Comparing network SV with matched diagonal SV addresses a different question: does dependence along shared state borders improve the forecast when the two specifications give each state the same marginal log-volatility innovation variance at a common precision?

\paragraph{Data and forecast targets.}
Let $v_t$ be the date on which BLS first released its state employment figures for month $t$. At $v_t$, we forecast growth in month $t+1$ using the seasonally adjusted total nonfarm payroll employment histories available on that date from \href{https://alfred.stlouisfed.org/}{ALFRED}. We check each state's final training observation against the figure in the corresponding release in the \href{https://www.bls.gov/bls/news-release/laus.htm}{BLS archive}. Appendix~\ref{app:payroll_vintages} illustrates the construction using the January 2023 forecast for Illinois. Write $E_{j,s}^{(v)}$ for state $j$'s payroll employment in month $s$ as published on date $v$. The outcome scored for state $j$ is
\[ g_{j,t+1}^{\mathrm{rel}}=100\log\left(\frac{E_{j,t+1}^{(v_{t+1})}}{E_{j,t}^{(v_{t+1})}}\right). \]
We construct the forecast using only the employment history available at $v_t$. To score it, we use the preliminary employment level for month $t+1$ and the revised level for month $t$, both published in the BLS release at $v_{t+1}$. We use a rolling window of 180 monthly VAR(1) transitions at every forecast origin. For example, the January 2023 forecast uses 181 monthly growth observations from December 2007 through December 2022. The window advances by one month at each subsequent origin. We include an intercept and divide each state's growth series by its training-window standard deviation without subtracting its mean.

\paragraph{Network comparison.}
Write the VAR(1) coefficient matrix as $B=[b_0,B_1]$, where $b_0\in\mathbb R^{12}$ is the intercept and $B_1\in\mathbb R^{12\times12}$ contains the lag coefficients. All four models use the same ridge prior, $\operatorname{vec}(B_1)\mid\tau\sim N(0,\tau^{-1}I_{144})$, with a separate prior on $b_0$. The three stochastic-volatility models differ only in the matrix $L_h$ entering the precision $\tau_hL_h$ of the log-volatility innovations. Let $W$ be the symmetric adjacency matrix of the state-border network and let $L=\operatorname{diag}(W\mathbf{1})-W$. We regularize and rescale the Laplacian by setting
\[ L_\varepsilon=L+\varepsilon I_{12},\qquad\widetilde L_\varepsilon=\frac{\operatorname{tr}(L_\varepsilon^{-1})}{12}L_\varepsilon, \]
with $\varepsilon=0.2$.
Independent SV sets $L_h=I_{12}$, and network SV sets $L_h=\widetilde L_\varepsilon$. Since $\operatorname{tr}(\widetilde L_\varepsilon^{-1})/12=1$, the two specifications have the same log-volatility innovation variance on average across states at a common $\tau_h$. The matched diagonal specification sets $L_h$ to a diagonal matrix with $j$th entry $1/(\widetilde L_\varepsilon^{-1})_{jj}$. It therefore matches the network model's marginal innovation variance for each state at a common $\tau_h$, while setting all cross-state innovation covariances to zero. This is the matched diagonal comparison studied in Theorem~\ref{thm:sv_log_score_gain}. Here, we estimate each model separately at each forecast origin and compare its joint predictive density with that of the other model at the released growth vector.

\paragraph{Forecast construction and scoring.}
Let $\mathcal F_t$ denote the information available at $v_t$, let $S_t$ be the diagonal matrix of training-window standard deviations, and let $x_t$ contain a leading one and the latest scaled growth vector. We estimate the three stochastic-volatility models using the Metropolis-within-Gibbs sampler in Section~\ref{sec:SV_extension}. For a posterior draw $\theta_t=(B,A,h_t,\tau_h)$, the next log-volatility innovation satisfies $\eta_{t+1}\sim N(0,(\tau_hL_h)^{-1})$. Let $g_{t+1}$ denote the twelve-state vector of payroll growth rates to be reported in the next BLS release, expressed as $100$ times monthly log changes. Since each state's growth is divided by its training-window standard deviation before fitting the VAR, the model's response is $S_t^{-1}g_{t+1}$. With $D_{t+1}=\operatorname{diag}\{\exp(h_t+\eta_{t+1})\}$, the forecast equation is
\[ S_t^{-1}g_{t+1}=Bx_t+A^{-1}D_{t+1}^{1/2}z_{t+1},\qquad z_{t+1}\sim N_{12}(0,I_{12}). \]
Multiplying by $S_t$ returns the forecast to the payroll growth units used for scoring:
\begin{equation}\label{normal_12_density_forecasting}
    (g_{t+1}\mid\mathcal F_t,\theta_t,\eta_{t+1},m)\sim N_{12}\left(S_tBx_t,\;S_tA^{-1}D_{t+1}A^{-\top}S_t\right).
\end{equation}
Let $f_m$ denote the Gaussian density in \eqref{normal_12_density_forecasting}. Averaging first over the next volatility innovation and then over the posterior gives
\[ p_m(g\mid\mathcal F_t)=\mathbb E_{\theta_t\mid\mathcal F_t,m}\left[\mathbb E_{\eta_{t+1}\mid\theta_t,m}\left[f_m(g\mid\mathcal F_t,\theta_t,\eta_{t+1})\right]\right]. \]
When BLS publishes the next release, we observe the twelve-state growth vector $g_{t+1}^{\mathrm{rel}}$. The monthly log score per state under model $m$ is $s_{m,t+1}=\tfrac{1}{12}\log p_m(g_{t+1}^{\mathrm{rel}}\mid\mathcal F_t)$. A higher score means that the forecast assigned greater joint density to the released outcome.

For the 2023 stochastic-volatility forecasts, let $R$ be the total number of retained posterior draws across the four chains. For draw $r$, let $\widehat p_{m,t+1}^{(r)}(g)$ denote the importance-sampling estimate of the inner expectation above, conditional on $\theta_t^{(r)}$. We use four batches of 128 importance draws per posterior draw. The reported monthly score is
\[ \widehat s_{m,t+1}=\frac{1}{12}\log\left(\frac{1}{R}\sum_{r=1}^{R}\widehat p_{m,t+1}^{(r)}\big(g_{t+1}^{\mathrm{rel}}\big)\right). \]

\paragraph{Forecast results for 2023.}
We evaluate all twelve target months from January through December 2023. As a fourth specification, we fit a VAR with the same lag-coefficient prior and a positive-definite innovation covariance matrix $\Sigma$ that is constant within each training window and re-estimated at each forecast origin. For the set $\mathcal T$ of twelve target months, Table~\ref{tab:payroll_calendar_2023} reports each model's mean score $\bar s_m=|\mathcal T|^{-1}\sum_{u\in\mathcal T}s_{m,u}$, the gain $\bar s_{\mathrm{network}}-\bar s_m$, and the number of months in which network SV scored higher.

\begin{table}[!htbp]
    \centering
    \begin{tabular}{lrrr}
    \hline
    Specification & Mean log score & Network SV gain & Months network SV wins \\
    \hline
    Network SV          &  0.0982 & ---    & ---  \\
    Independent SV      &  0.0883 & 0.0099 & 8/12 \\
    Matched diagonal SV &  0.0853 & 0.0129 & 8/12 \\
    Constant covariance & -0.0370 & 0.1352 & 10/12 \\
    \hline
    \end{tabular}
    \caption{Real-time density forecasts of Midwest payroll growth, January--December 2023. Scores are joint log predictive densities divided by twelve, the number of states.}
    \label{tab:payroll_calendar_2023}
\end{table}

Independent SV improved the mean score by 0.1253 relative to the constant-covariance VAR. Network SV scored higher than matched diagonal SV in eight of twelve months, with a mean gain of 0.0129. The mean gain was 0.0032 when December was excluded. The matched diagonal specification preserves each state's marginal log-volatility innovation variance at a common precision while removing cross-state dependence among the increments. The positive mean gain therefore suggests that the dependence structure implied by shared borders contributes to the joint density forecasts, although the magnitude of the gain is modest over the twelve releases considered.

\paragraph{Sensitivity to variable ordering.} Forecasts from triangular stochastic-volatility models can depend on the ordering of the variables \citep{arias2023macroeconomic}. We therefore reestimate the three stochastic-volatility models under the reverse ordering of the states and three randomly selected permutations of the original ordering, permuting the border network accordingly. Under all four alternative orderings, network SV achieves a higher mean joint log score than both independent SV and matched diagonal SV. The mean gain over matched diagonal SV ranges from 0.0297 to 0.0496 per state, compared with 0.0129 under the original ordering, and remains positive in each case when December is excluded. Although the magnitude of the gain varies with the ordering, the ranking of the four models by mean log score is the same across all five orderings.

\vspace{0.5cm}
\noindent\textbf{Code availability.}
All code used for the simulations and empirical analysis is available on \href{https://github.com/andreoupanos/bnvar-stochastic-volatility}{GitHub}. We ran the analyses on the Longleaf cluster at the University of North Carolina at Chapel Hill.

\vspace{0.5cm}
\noindent\textbf{Acknowledgements.} We thank Todd Clark for his suggestions on the exposition of the network priors and the interpretation of the risk comparison. We thank Massimiliano Marcellino for suggesting the sensitivity analysis on variable ordering and for drawing our attention to his related work with Florian Huber, Gary Koop, and Tobias Scheckel.

\vspace{0.5cm}
\noindent\textbf{Statement of AI use.} The authors acknowledge the use of GPT-6 Astra (OpenAI) and Claude Opus 5.5 (Anthropic) to help identify relevant literature, write and review code for the simulations and empirical analysis, check mathematical arguments, and revise the exposition. The authors take full responsibility for the manuscript, its results, and their interpretation.

\FloatBarrier
\bibliographystyle{apalike}
\bibliography{BNVAR_references}

\setcounter{section}{0}
\setcounter{equation}{0}
\setcounter{table}{0}
\setcounter{figure}{0}
\renewcommand{\theequation}{\Alph{section}.\arabic{equation}}
\renewcommand\thetable{\Alph{section}.\arabic{table}}
\renewcommand\thefigure{\Alph{section}.\arabic{figure}}
\renewcommand\thesection{\Alph{section}}
\renewcommand\thesubsection{\Alph{section}.\arabic{subsection}}

\appendix
\section{Likelihood for the homoskedastic VAR}\label{appendix-derivations/likelihood}
Let $y=\operatorname{vec}(Y)$ and $\beta=\operatorname{vec}(B^\top)$. Multiplying the one-step Gaussian densities conditional on the initial observations and stacking the realized innovations gives
\begin{align*}
    p(Y\mid B,\Sigma) &\propto |\Sigma|^{-T_0/2}\exp\left(-\frac12\,\mathrm{vec}(Y-XB^\top)^\top(\Sigma^{-1}\otimes I_{T_0})\mathrm{vec}(Y-XB^\top)\right) \\[5pt] &=
    |\Sigma|^{-T_0/2}\exp\left(-\frac12\big(y-(I_d\otimes X)\beta\big)^\top(\Sigma^{-1}\otimes I_{T_0})\big(y-(I_d\otimes X)\beta\big)\right),
\end{align*}
where in the equality above we used 
$$\mathrm{vec}(Y-XB^\top)=\mathrm{vec}(Y)-\mathrm{vec}(XB^\top)=\mathrm{vec}(Y)-(I_d\otimes X)\mathrm{vec}(B^\top)=\mathrm{vec}(Y)-(I_d\otimes X)\beta.$$
The quantity inside the exponential is decomposed as 
\begin{align*}
    &\big(y-(I_d\otimes X)\beta\big)^\top(\Sigma^{-1}\otimes I_{T_0})\big(y-(I_d\otimes X)\beta\big) \\[5pt] &\hspace{5mm}=
    y^\top(\Sigma^{-1}\otimes I_{T_0})y-2((I_d\otimes X)\beta)^\top(\Sigma^{-1}\otimes I_{T_0})y\\[-2pt] &\qquad {}+((I_d\otimes X)\beta)^\top(\Sigma^{-1}\otimes I_{T_0})(I_d\otimes X)\beta \\[5pt] &\hspace{5mm}=
    y^\top(\Sigma^{-1}\otimes I_{T_0})y-2\beta^\top(I_d\otimes X^\top)(\Sigma^{-1}\otimes I_{T_0})\text{vec}(Y)\\[-2pt] &\qquad {}+\beta^\top(I_d\otimes X^\top)(\Sigma^{-1}\otimes I_{T_0})(I_d\otimes X)\beta \\[5pt] &\hspace{5mm}=
    y^\top(\Sigma^{-1}\otimes I_{T_0})y-2\beta^\top(I_d\otimes X^\top)\text{vec}(Y\Sigma^{-1})+\beta^\top(\Sigma^{-1}\otimes X^\top)(I_d\otimes X)\beta \\[5pt] &\hspace{5mm}=
    y^\top(\Sigma^{-1}\otimes I_{T_0})y-2\beta^\top\text{vec}(X^\top Y\Sigma^{-1})+\beta^\top(\Sigma^{-1}\otimes X^\top X)\beta.
\end{align*}
Dropping terms not depending on $B$ and setting $\widetilde{Q}_{\text{like}}=\Sigma^{-1}\otimes(X^\top X)\in\mathbb R^{d(1+dp)\times d(1+dp)}$, $\widetilde{c}=\mathrm{vec}(X^\top Y\Sigma^{-1})\in\mathbb R^{d(1+dp)}$, the log-likelihood is given by
\[ \log p(Y\mid B,\Sigma)=-\frac12\left(\beta^\top \widetilde{Q}_{\text{like}}\,\beta-2\,\beta^\top \widetilde{c}\right)+\mathrm{const}. \]
Let $m=1+dp$ and let $K$ be the $dm\times dm$ permutation matrix that maps $b=\operatorname{vec}(B)$ to $\beta=\operatorname{vec}(B^\top)$. Explicitly, for $i=1,\ldots,d$ and $j=1,\ldots,m$, its entry in row $j+(i-1)m$ and column $i+(j-1)d$ is one, and all other entries are zero. Thus, $\beta=Kb$ and $K^{-1}=K^\top$. Substituting $\beta=Kb$ in the preceding display gives
\[ Q_{\mathrm{like}}(\Sigma)=K^\top\widetilde{Q}_{\mathrm{like}}K=(X^\top X)\otimes\Sigma^{-1} \]
and
\[ c(\Sigma)=K^\top\widetilde{c}=\operatorname{vec}(\Sigma^{-1}Y^\top X). \]
These expressions give the log-likelihood in~\eqref{log-likelihood}.

\section{Proofs of technical results}\label{appendix-Proofs_technical_results}

\begin{proof}[Proof of Proposition~\ref{prop:conditional_posteriors}]
    Fix $\Sigma$ and $\tau$. By Bayes' formula, the posterior density of $b$ is proportional to the likelihood times the coefficient prior. The likelihood given $(b,\Sigma)$ does not depend on $\tau$, and the prior on $b$ given $\tau$ does not depend on $\Sigma$. Substituting \eqref{log-likelihood} and \eqref{eq:coef_prior_precision} gives
    \begin{align*}
        \log p(b\mid Y,\Sigma,\tau)
        &=\log p(Y\mid b,\Sigma)+\log p(b\mid\tau)+\mathrm{const} \\
        &=-\frac12 b^\top\big(Q_{\mathrm{like}}(\Sigma)+Q_{\mathrm{prior}}(\tau)\big)b
          +b^\top c(\Sigma)+\mathrm{const}.
    \end{align*}
    Write $Q_{\mathrm{post}}=Q_{\mathrm{like}}(\Sigma)+Q_{\mathrm{prior}}(\tau)$. Since $X^\top X\succeq0$ and $\Sigma^{-1}\succ0$, their Kronecker product $Q_{\mathrm{like}}(\Sigma)$ is positive semidefinite. By \eqref{identity-quadraticform_Laplacian}, $L\succeq0$, so $L_\varepsilon=L+\varepsilon I_d\succ0$. Both diagonal blocks of $Q_{\mathrm{prior}}(\tau)$ in \eqref{eq:coef_prior_precision} are therefore positive definite. Hence, $Q_{\mathrm{post}}\succ0$ for any rank of $X$. Set $\mu_{\mathrm{post}}=Q_{\mathrm{post}}^{-1}c(\Sigma)$. Since $Q_{\mathrm{post}}\mu_{\mathrm{post}}=c(\Sigma)$, the terms involving $b$ in the preceding log posterior satisfy
    \begin{align*}
        -\frac12 b^\top Q_{\mathrm{post}}b+b^\top c(\Sigma)
        &=-\frac12(b-\mu_{\mathrm{post}})^\top Q_{\mathrm{post}}(b-\mu_{\mathrm{post}})
          +\frac12\mu_{\mathrm{post}}^\top Q_{\mathrm{post}}\mu_{\mathrm{post}}.
    \end{align*}
    The last term does not depend on $b$, so the conditional posterior of $b$ is $N(\mu_{\mathrm{post}},Q_{\mathrm{post}}^{-1})$, as in \eqref{posterior_b}.
    
    For the conditional law of $\Sigma$, fix $B$ and let $E=Y-XB^\top$. Since $E^\top E=\sum_{t=p+1}^T\varepsilon_t\varepsilon_t^\top$, the Gaussian likelihood in \eqref{likelihood_as_a_product} gives
    \[ p(Y\mid B,\Sigma)\propto |\Sigma|^{-T_0/2}\exp\left(-\frac12\operatorname{tr}(E^\top E\Sigma^{-1})\right). \]
    Multiplying by the $\mathcal{IW}(\nu_0,S_0)$ prior density from Section~\ref{subsec:priors} gives
    \[ p(\Sigma\mid B,Y)\propto |\Sigma|^{-(\nu_0+T_0+d+1)/2}\exp\left(-\frac12\operatorname{tr}\big((S_0+E^\top E)\Sigma^{-1}\big)\right), \]
    the inverse-Wishart density in \eqref{posterior_Sigma} up to normalization.
    
    Finally, by \eqref{eq:coef_prior_precision}, the precision of $\operatorname{vec}(\widetilde B)$ given $\tau$ is $\tau(I_{dp}\otimes L_\varepsilon)$. This block has dimension $d^2p$, so its determinant contributes a factor $\tau^{d^2p/2}$ to the Gaussian density. Its quadratic form is $\tau\operatorname{tr}(\widetilde B^\top L_\varepsilon\widetilde B)$. Multiplying the resulting density by the $\operatorname{Gamma}(a_\tau,b_\tau)$ prior from Section~\ref{subsec:priors} gives
    \[ p(\tau\mid\widetilde B)\propto\tau^{a_\tau+d^2p/2-1}\exp\left(-\tau\left(b_\tau+\frac12\operatorname{tr}(\widetilde B^\top L_\varepsilon\widetilde B)\right)\right), \]
    which is the Gamma kernel in \eqref{posterior_tau}.
\end{proof}

\begin{proof}[Proof of Proposition~\ref{prop:gls_characterization}]
Fix $(\Sigma,\tau)$ and write $b=\operatorname{vec}(B)$. The definitions following \eqref{log-likelihood} give $Q_{\mathrm{like}}(\Sigma)=(X^\top X)\otimes\Sigma^{-1}$ and $c(\Sigma)=\operatorname{vec}(\Sigma^{-1}Y^\top X)$. Expanding the residual sum of squares in \eqref{eq:pen_gls_objective} gives
\begin{align}
    \operatorname{tr}\big((Y-XB^\top)\Sigma^{-1}(Y-XB^\top)^\top\big)
    &=\operatorname{tr}(Y\Sigma^{-1}Y^\top)-2\operatorname{tr}(B^\top\Sigma^{-1}Y^\top X)+\operatorname{tr}(B^\top\Sigma^{-1}BX^\top X) \notag\\[5pt]
    &=\operatorname{tr}(Y\Sigma^{-1}Y^\top)-2b^\top c(\Sigma)+b^\top Q_{\mathrm{like}}(\Sigma)b. \label{eq:gls_residual_expansion}
\end{align}
The second equality uses $\operatorname{tr}(H^\top J)=\operatorname{vec}(H)^\top\operatorname{vec}(J)$ and $\operatorname{vec}(\Sigma^{-1}BX^\top X)=Q_{\mathrm{like}}(\Sigma)b$. Since $B=(a_0,\widetilde B)$, the vector $b$ stacks $a_0$ followed by the columns $\widetilde B_{\cdot,1},\ldots,\widetilde B_{\cdot,dp}$. By \eqref{eq:coef_prior_precision}, the intercept block of $Q_{\mathrm{prior}}(\tau)$ is $\kappa I_d$ and its lag block contains $dp$ diagonal copies of $\tau L_\varepsilon$. Thus,
\begin{equation}\label{eq:gls_penalty_expansion}
    b^\top Q_{\mathrm{prior}}(\tau)b=\kappa\|a_0\|_2^2+\tau\sum_{\ell=1}^{dp}\widetilde B_{\cdot,\ell}^\top L_\varepsilon\widetilde B_{\cdot,\ell}=\kappa\|a_0\|_2^2+\tau\operatorname{tr}(\widetilde B^\top L_\varepsilon\widetilde B), 
\end{equation}
where the $\ell$th summand is the $\ell$th diagonal entry of $\widetilde B^\top L_\varepsilon\widetilde B$.

Substituting \eqref{eq:gls_residual_expansion} and \eqref{eq:gls_penalty_expansion} into \eqref{eq:pen_gls_objective} and using $Q_{\mathrm{post}}=Q_{\mathrm{like}}(\Sigma)+Q_{\mathrm{prior}}(\tau)$ from \eqref{posterior_b} gives
\[ \mathcal L(B;\Sigma,\tau)=b^\top Q_{\mathrm{post}}b-2b^\top c(\Sigma)+\operatorname{tr}(Y\Sigma^{-1}Y^\top). \]
Viewing $\mathcal L$ as a function of $b=\operatorname{vec}(B)$ at fixed $(\Sigma,\tau)$, its gradient and Hessian are
\[ \nabla_b\mathcal L(B;\Sigma,\tau)=2Q_{\mathrm{post}}b-2c(\Sigma),\qquad \nabla_b^2\mathcal L(B;\Sigma,\tau)=2Q_{\mathrm{post}}. \]
By the proof of Proposition~\ref{prop:conditional_posteriors}, $Q_{\mathrm{post}}\succ0$. Hence, the objective is strictly convex, and its unique minimizer solves $Q_{\mathrm{post}}\widehat b=c(\Sigma)$. Since vectorization is one-to-one, the unique minimizing matrix $\widehat B$ satisfies $\operatorname{vec}(\widehat B)=Q_{\mathrm{post}}^{-1}c(\Sigma)$. By \eqref{posterior_b}, this vector is both the mean and the mode of the Gaussian conditional posterior of $b$.
\end{proof}

\begin{proof}[Proof of Proposition~\ref{prop:pred_risk_bias_variance}]
    Throughout this proof, $X$, $\Sigma$, and $\tau$ are fixed. Write $Q_{\mathrm{like}}=Q_{\mathrm{like}}(\Sigma)$, $Q_{\mathrm{prior}}=Q_{\mathrm{prior}}(\tau)$, $Q_{\mathrm{post}}=Q_{\mathrm{like}}+Q_{\mathrm{prior}}$, and $\widehat b=\operatorname{vec}(\widehat B(\Sigma,\tau))$. Substituting $Y=XB_0^\top+E$ from \eqref{eq:fixed_design_experiment} into the definition of $c(\Sigma)$ following \eqref{log-likelihood} gives
    \begin{equation}\label{eq:fixed_design_score_split}
        c(\Sigma)=Q_{\mathrm{like}}b_0+\xi,\qquad
        \xi=\operatorname{vec}(\Sigma^{-1}E^\top X)\sim N(0,Q_{\mathrm{like}}).
    \end{equation}
    Indeed, the identity $\operatorname{vec}(HJK)=(K^\top\otimes H)\operatorname{vec}(J)$ gives $\operatorname{vec}(\Sigma^{-1}B_0X^\top X)=Q_{\mathrm{like}}b_0$ and $\xi=(X^\top\otimes\Sigma^{-1})\operatorname{vec}(E^\top)$. The vector $\operatorname{vec}(E^\top)$ stacks the independent $N(0,\Sigma)$ regression errors by date. Hence, $\xi$ is centered Gaussian with covariance
    \[ (X^\top\otimes\Sigma^{-1})(I_{T_0}\otimes\Sigma)(X\otimes\Sigma^{-1})=(X^\top X)\otimes\Sigma^{-1}=Q_{\mathrm{like}}. \]
    By \eqref{posterior_b}, $\widehat b=Q_{\mathrm{post}}^{-1}c(\Sigma)$. Using \eqref{eq:fixed_design_score_split} and $Q_{\mathrm{like}}=Q_{\mathrm{post}}-Q_{\mathrm{prior}}$ yields
    \begin{equation}\label{eq:delta_decomp}
        \delta:=\widehat b-b_0=-Q_{\mathrm{post}}^{-1}Q_{\mathrm{prior}}b_0+Q_{\mathrm{post}}^{-1}\xi.
    \end{equation}
    By \eqref{eq:prediction_norm_vectorized}, the squared prediction loss is $\delta^\top Q_{\mathrm{like}}\delta$. Write $v=Q_{\mathrm{post}}^{-1}Q_{\mathrm{prior}}b_0$. Substituting $\delta=-v+Q_{\mathrm{post}}^{-1}\xi$ from \eqref{eq:delta_decomp} gives
    \begin{equation}\label{eq:fixed_design_loss_expansion}
        \delta^\top Q_{\mathrm{like}}\delta=v^\top Q_{\mathrm{like}}v-2v^\top Q_{\mathrm{like}}Q_{\mathrm{post}}^{-1}\xi+\xi^\top Q_{\mathrm{post}}^{-1}Q_{\mathrm{like}}Q_{\mathrm{post}}^{-1}\xi.
    \end{equation}
    The middle term has expectation $-2v^\top Q_{\mathrm{like}}Q_{\mathrm{post}}^{-1}\mathbb E[\xi]=0$ by \eqref{eq:fixed_design_score_split}. For the last term, let $H=Q_{\mathrm{post}}^{-1}Q_{\mathrm{like}}Q_{\mathrm{post}}^{-1}$. Since $\xi^\top H\xi=\operatorname{tr}(H\xi\xi^\top)$ and $\mathbb E[\xi\xi^\top]=Q_{\mathrm{like}}$ by \eqref{eq:fixed_design_score_split}, we get
    \[ \mathbb E[\xi^\top H\xi]=\operatorname{tr}\big(H\mathbb E[\xi\xi^\top]\big)=\operatorname{tr}\big(Q_{\mathrm{post}}^{-1}Q_{\mathrm{like}}Q_{\mathrm{post}}^{-1}Q_{\mathrm{like}}\big)=\operatorname{tr}\big(Q_{\mathrm{like}}Q_{\mathrm{post}}^{-1}Q_{\mathrm{like}}Q_{\mathrm{post}}^{-1}\big). \]
    Taking expectations in \eqref{eq:fixed_design_loss_expansion} and using $v^\top Q_{\mathrm{like}}v=\|Q_{\mathrm{like}}^{1/2}v\|_2^2$ for the first term gives
    \begin{equation}\label{eq:pred_risk_exact}
        \mathbb E\big[\|\widehat B(\Sigma,\tau)-B_0\|_{\mathrm{pred},\Sigma}^2\big]=\|Q_{\mathrm{like}}^{1/2}Q_{\mathrm{post}}^{-1}Q_{\mathrm{prior}}b_0\|_2^2+\operatorname{tr}\big(Q_{\mathrm{like}}Q_{\mathrm{post}}^{-1}Q_{\mathrm{like}}Q_{\mathrm{post}}^{-1}\big).
    \end{equation}
    
    To bound the variance term in \eqref{eq:pred_risk_exact}, set $S=Q_{\mathrm{post}}^{-1/2}$ and $M=SQ_{\mathrm{like}}S$. The proof of Proposition~\ref{prop:conditional_posteriors} gives $Q_{\mathrm{like}}\succeq0$ and $Q_{\mathrm{post}}-Q_{\mathrm{like}}=Q_{\mathrm{prior}}\succ0$. For any vector $x$, take $y=Sx$. Then,
    \[ 0\leq x^\top Mx=y^\top Q_{\mathrm{like}}y\leq y^\top Q_{\mathrm{post}}y=x^\top x, \]
    where the last equality follows from $SQ_{\mathrm{post}}S=I$. Let $\mu_1,\ldots,\mu_r$ be the eigenvalues of the symmetric matrix $M$, counted with multiplicity. For a unit eigenvector $x$ corresponding to $\mu_j$, the preceding inequality gives $0\leq x^\top Mx=\mu_j\leq1$. Thus, $\mu_j^2\leq\mu_j$ for each $j$. By the spectral theorem, $M^2$ has eigenvalues $\mu_1^2,\ldots,\mu_r^2$, so
    \[ \operatorname{tr}(M^2)=\sum_{j=1}^r\mu_j^2\leq\sum_{j=1}^r\mu_j=\operatorname{tr}(M). \] 
    Since $S^2=Q_{\mathrm{post}}^{-1}$ and $M=SQ_{\mathrm{like}}S$, cyclicity of the trace gives the following bound on the second term in \eqref{eq:pred_risk_exact}:
    \begin{align*}
        \operatorname{tr}(Q_{\mathrm{like}}Q_{\mathrm{post}}^{-1}Q_{\mathrm{like}}Q_{\mathrm{post}}^{-1}) &=\operatorname{tr}(Q_{\mathrm{like}}S^2Q_{\mathrm{like}}S^2)=\operatorname{tr}\big((SQ_{\mathrm{like}}S)^2\big)=\operatorname{tr}(M^2) \\[5pt]
        &\leq\operatorname{tr}(M)=\operatorname{tr}(SQ_{\mathrm{like}}S)=\operatorname{tr}(Q_{\mathrm{like}}S^2)=\operatorname{tr}(Q_{\mathrm{like}}Q_{\mathrm{post}}^{-1}).
    \end{align*}
    Substituting this upper bound for the variance term in \eqref{eq:pred_risk_exact} gives \eqref{eq:pred_risk_bound}.
\end{proof}

\begin{proof}[Proof of Theorem~\ref{thm:graph_spectral_risk_comparison}]
Let $b_0=\operatorname{vec}(B_0)$ and $\widehat b_G=\operatorname{vec}(\widehat B_G)$. In the model without an intercept, $X$ has $q$ columns. Specializing \eqref{log-likelihood} and \eqref{eq:fixed_design_score_split} to $\Sigma=\sigma^2I_d$ gives $Q_{\mathrm{like}}=(\sigma^{-2}X^\top X)\otimes I_d$ and $c(\sigma^2I_d)=\sigma^{-2}\operatorname{vec}(Y^\top X)=Q_{\mathrm{like}}b_0+\xi$, with $\xi\sim N(0,Q_{\mathrm{like}})$. Thus, the posterior mean in \eqref{posterior_b}, with prior precision $Q_G$, satisfies
\[ (Q_{\mathrm{like}}+Q_G)\widehat b_G=Q_{\mathrm{like}}b_0+\xi. \]
Write $D_a=\operatorname{diag}(a_1,\ldots,a_q)$, $D_p=\operatorname{diag}(p_1,\ldots,p_d)$, and $\Pi=V\otimes U$. Using the identities $(H\otimes J)(K\otimes M)=(HK)\otimes(JM)$ and $(H\otimes J)^\top=H^\top\otimes J^\top$, we obtain
\begin{align*}
    \Pi^\top Q_{\mathrm{like}}\Pi&=(V^\top\sigma^{-2}X^\top XV)\otimes(U^\top I_d U)=D_a\otimes I_d, \\[5pt]
    \Pi^\top Q_G\Pi&=(V^\top I_q V)\otimes\big(U^\top(\tau_0 I_d+\tau_GL)U\big)=I_q\otimes D_p.
\end{align*}
Orthogonality of $\Pi$ yields $\Pi^\top\Pi=I_{dq}$. The identity $\operatorname{vec}(HJK)=(K^\top\otimes H)\operatorname{vec}(J)$ gives $\Pi^\top\operatorname{vec}(B)=\operatorname{vec}(U^\top BV)$. Under column-stacking, coordinate $(j,k)$ is entry $(k-1)d+j$ of this vector.

Write $\widehat\theta_{jk}=(U^\top\widehat B_GV)_{jk}$ and let $\zeta_{jk}$ be the same coordinate of $\Pi^\top\xi$. The transformed noise has law $N(0,D_a\otimes I_d)$, so $\mathbb E[\zeta_{jk}]=0$ and $\operatorname{Var}(\zeta_{jk})=a_k$. In the $k$th diagonal block, row $j$ has likelihood precision $a_k$ and prior precision $p_j$. Multiplying the posterior equation by $\Pi^\top$ therefore gives $(a_k+p_j)\widehat\theta_{jk}=a_k\theta_{jk}+\zeta_{jk}$. With $s_{jk}=\frac{a_k}{a_k+p_j}$ and $d_{jk}=\widehat\theta_{jk}-\theta_{jk}$, it follows that
\begin{equation}\label{eq:spectral_error_moments}
    \mathbb E[d_{jk}]=-(1-s_{jk})\theta_{jk},\qquad
    \operatorname{Var}(d_{jk})=\frac{a_k}{(a_k+p_j)^2}.
\end{equation}

Set $\delta=\operatorname{vec}(\widehat B_G-B_0)$ and $\widetilde\delta=\Pi^\top\delta$, whose $(j,k)$ coordinate is $d_{jk}$. Apply \eqref{eq:prediction_norm_vectorized} with $D=\widehat B_G-B_0$ and $\Sigma=\sigma^2I_d$. Since $\delta=\Pi\widetilde\delta$, we have
\begin{align*}
    \|\widehat B_G-B_0\|_{\mathrm{pred},\sigma^2I_d}^2
    &=\delta^\top Q_{\mathrm{like}}\delta
     =\widetilde\delta^\top(\Pi^\top Q_{\mathrm{like}}\Pi)\widetilde\delta \\
    &=\widetilde\delta^\top(D_a\otimes I_d)\widetilde\delta
     =\sum_{j=1}^d\sum_{k=1}^q a_k d_{jk}^2 .
\end{align*}
Taking expectations over the regression errors gives $R_G=\sum_{j=1}^d\sum_{k=1}^q a_k\mathbb E[d_{jk}^2]$. For each graph direction $j$ and design direction $k$, the corresponding summand is
\begin{align*}
    a_k\mathbb E[d_{jk}^2]
    &=a_k\big(\mathbb E[d_{jk}]\big)^2+a_k\operatorname{Var}(d_{jk}) \\
    &=a_k(1-s_{jk})^2\theta_{jk}^2+\frac{a_k^2}{(a_k+p_j)^2}
     =a_k(1-s_{jk})^2\theta_{jk}^2+s_{jk}^2,
\end{align*}
where the second equality uses \eqref{eq:spectral_error_moments} and the last uses $s_{jk}=\frac{a_k}{a_k+p_j}$. Summing over $j$ and $k$ proves \eqref{eq:graph_spectral_exact_risk}. Setting $\tau_G=0$ replaces $p_j$ by $\tau_0$ and $s_{jk}$ by $s_{0k}$, giving the isotropic ridge risk.

By \eqref{eq:spectral_error_moments}, replacing $p_j$ by a generic prior precision $r>0$ gives coordinate bias $-\frac{r\theta_{jk}}{a_k+r}$. Squaring this bias and applying the prediction weight $a_k$ gives
\[
    a_k\left(1-\frac{a_k}{a_k+r}\right)^2\theta_{jk}^2=f_{a_k}(r)\theta_{jk}^2,
    \qquad f_a(r)=\frac{ar^2}{(a+r)^2}.
\]
For $a>0$, $f'_a(r)=2a^2r/(a+r)^3$ and $f''_a(r)=2a^2(a-2r)/(a+r)^4$. Thus, $f'_a$ attains its maximum $8/27$ at $r=a/2$. For $a=0$, $f_a$ vanishes identically. Since $p_j-\tau_0=\tau_G\lambda_j\geq0$, the mean value theorem gives
\begin{equation}\label{eq:spectral_bias_increment}
    0\leq f_{a_k}(p_j)-f_{a_k}(\tau_0)\leq \frac{8}{27}\tau_G\lambda_j .
\end{equation}
Set $\Theta_0=U^\top B_0V$ and $D_\lambda=\operatorname{diag}(\lambda_1,\ldots,\lambda_d)$. Since $UD_\lambda U^\top=L$ and $VV^\top=I_q$, cyclicity of the trace gives
\begin{equation}\label{eq:spectral_graph_energy}
    \sum_{j,k}\lambda_j\theta_{jk}^2=\operatorname{tr}(\Theta_0^\top D_\lambda\Theta_0)
    =\operatorname{tr}(V^\top B_0^\top LB_0V)=\operatorname{tr}(B_0^\top LB_0).
\end{equation}
Subtracting the two risks in \eqref{eq:graph_spectral_exact_risk} and applying \eqref{eq:spectral_bias_increment} and \eqref{eq:spectral_graph_energy} gives
\begin{align*}
    R_G-R_{\mathrm{iso}}
    &=\sum_{j,k}\big(f_{a_k}(p_j)-f_{a_k}(\tau_0)\big)\theta_{jk}^2-\sum_{j,k}(s_{0k}^2-s_{jk}^2) \\[5pt]
    &\leq \frac{8\tau_G}{27}\operatorname{tr}(B_0^\top LB_0)-\sum_{j,k}(s_{0k}^2-s_{jk}^2),
\end{align*}
which proves \eqref{eq:graph_vs_isotropic_risk_bound}.
\end{proof}

\begin{proof}[Proof of Lemma~\ref{lem:sv_squared_innovations}]
Fix $m\in\{G,D\}$. The VAR innovation is $\varepsilon_{t+1}=A^{-1}\Lambda_{t+1}^{1/2}z_{t+1}$. Conditional on $(h_t,h_{t+1})$, $\Lambda_{t+1}$ is fixed and $z_{t+1}$ has law $N(0,I_d)$. Thus, the conditional mean of $\varepsilon_{t+1}$ is zero, its conditional covariance is $A^{-1}\Lambda_{t+1}A^{-\top}$, and the law of total covariance gives
\begin{align*}
    \operatorname{Var}_m(\varepsilon_{t+1}\mid h_t)
    &=\mathbb E_m\left[\operatorname{Var}_m(\varepsilon_{t+1}\mid h_t,h_{t+1})\mid h_t\right]+\operatorname{Var}_m\left(\mathbb E_m[\varepsilon_{t+1}\mid h_t,h_{t+1}]\mid h_t\right) \\[5pt]
    &=A^{-1}\mathbb E_m[\Lambda_{t+1}\mid h_t]A^{-\top}.
\end{align*}
For $Z\sim N(\mu,s^2)$, we have $\mathbb E[e^Z]=\exp(\mu+s^2/2)$. In \eqref{eq:network_RW}, $h_{j,t+1}\mid h_t\sim N(h_{j,t},(C_m)_{jj})$. Thus, the diagonal entry $j$ of $\mathbb E_m[\Lambda_{t+1}\mid h_t]$ is $v_j=\exp\{h_{j,t}+(C_m)_{jj}/2\}$. The same holds for $m\in\{G,D\}$. This proves the first identity.

For the second identity, $u_{j,t+1}^2=\exp(h_{j,t}+e_{j,t+1})z_{j,t+1}^2$, so $\mathbb E_m[u_{j,t+1}^2\mid h_t]=v_j$. For $i\ne j$, the standardized shocks are independent of each other and of the volatility path, giving $\mathbb E[z_{i,t+1}^2 z_{j,t+1}^2]=1$. The sum $e_{i,t+1}+e_{j,t+1}$ is centered Gaussian with variance $(C_m)_{ii}+(C_m)_{jj}+2(C_m)_{ij}$. By the same exponential moment,
\begin{align*}
    \mathbb E_m[u_{i,t+1}^2u_{j,t+1}^2\mid h_t]
    &=e^{h_{i,t}+h_{j,t}}\mathbb E_m[\exp(e_{i,t+1}+e_{j,t+1})] \\
    &=e^{h_{i,t}+h_{j,t}}\exp\left\{\frac12\big((C_m)_{ii}+(C_m)_{jj}+2(C_m)_{ij}\big)\right\} \\
    &=v_iv_j\exp\{(C_m)_{ij}\}.
\end{align*}
Subtracting the product of the conditional means $\mathbb E_m[u_{i,t+1}^2\mid h_t]\mathbb E_m[u_{j,t+1}^2\mid h_t]=v_iv_j$ from this joint moment yields \eqref{lem:sv_squared_innovations:cov_identity}.
\end{proof}

\begin{proof}[Proof of Theorem~\ref{thm:sv_log_score_gain}]
    Fix $y_{1:p}$. For $m\in\{*,G,D\}$, let $P_m$ be the law of the observed trajectory $y_{p+1:T}$ under increment covariance $C_m$, and write $g_m$ for its density. The three models share $A$, $B$, the initial law of $h_p$, and the conditional observation law given the volatility path. Changing $C_m$ changes the distribution over paths used to obtain $g_m$. Applying the multiplication rule for conditional densities one date at a time gives
    \[ g_m(y_{p+1:T})=\prod_{t=p+1}^{T}p_m(y_t\mid y_{1:t-1}). \]
    Thus, the sum of log predictive density ratios in \eqref{eq:sv_score_definition} equals $\log(g_G/g_D)$ evaluated at the observed trajectory. Writing $\log(g_G/g_D)=\log(g_*/g_D)-\log(g_*/g_G)$ and integrating against $g_*$ gives
    \begin{equation}\label{eq:sv_score_kl_difference}
        \mathcal G_{T_0}=\mathrm{KL}(P_*\|P_D)-\mathrm{KL}(P_*\|P_G).
    \end{equation}
    We first give an upper bound on the network divergence and verify that both divergences in \eqref{eq:sv_score_kl_difference} are finite.
    
    Let $H=(h_p,e_{p+1:T})$ and let $\widetilde P_m$ be the joint law of $(H,y_{p+1:T})$ conditional on $y_{1:p}$. Given $H$, the state equation \eqref{eq:network_RW} determines the volatility path. The initial law and the observation density conditional on $H$ are common to all three models, so only the increment densities remain in the joint likelihood ratio. Writing $q_m$ for the $N(0,C_m)$ density, we obtain 
    \[ \mathrm{KL}(\widetilde P_*\|\widetilde P_m)=\mathbb E_*\left[\log\prod_{t=p+1}^T\frac{q_*(e_t)}{q_m(e_t)}\right]=T_0\,\mathrm{KL}\left(N(0,C_*)\,\middle\|\,N(0,C_m)\right), \]
    for $m\in\{G,D\}$.
    The product follows from independence of the increments, and each summand in its expected log has the one-increment Gaussian divergence. The projection $(H,y_{p+1:T})\mapsto y_{p+1:T}$ retains only the observed trajectory, whose law is $P_*$ under the true model and $P_m$ under model $m$. By the data processing inequality, applying this projection cannot increase KL divergence. Hence, $\mathrm{KL}(P_*\|P_m)\leq\mathrm{KL}(\widetilde P_*\|\widetilde P_m)$, which is finite because $C_*$ and $C_m$ are positive definite. Taking $m=G$ and using the definition of $\mathcal K_G$ gives
    \begin{equation}\label{eq:sv_network_kl_upper}
        \mathrm{KL}(P_*\|P_G)\leq\mathrm{KL}(\widetilde P_*\|\widetilde P_G)=T_0\mathcal K_G.
    \end{equation}
    
    For a lower bound on $\mathrm{KL}(P_*\|P_D)$, write $u_t=A(y_t-Bx_t)$ and $\xi_{j,t}=\log z_{j,t}^2$. Both $u_t$ and the differences $W_{j,t}=\log u_{j,t}^2-\log u_{j,t-1}^2$ are functions of the observed trajectory and the fixed initial observations. The logarithms exist almost surely because a Gaussian observation shock equals zero with probability zero. Since $u_{j,t}=\exp(h_{j,t}/2)z_{j,t}$, \eqref{eq:network_RW} gives
    \[ W_t=e_t+\xi_t-\xi_{t-1},\qquad t=p+2,\ldots,T . \]
    The observation noise $\xi_t-\xi_{t-1}$ has independent coordinates with finite second moments and is independent of $e_t$. Consequently, for $i\ne j$, $\operatorname{Cov}_*(W_{i,t},W_{j,t})=(C_*)_{ij}$. A nonzero off-diagonal entry rules out independence of these coordinates, so $F_*\ne\bigotimes_j F_{*,j}$ and $\mathcal I_*>0$.
    
    Set $k=\lfloor T_0/2\rfloor$. For $k\geq1$, retain $W_{p+2},W_{p+4},\ldots,W_{p+2k}$. They are independent under each model because they use distinct state increments and disjoint pairs of observation shocks. Let $F_D$ be the law of a single $W_t$ under $P_D$. Since $C_D$ is diagonal, the Gaussian increment has independent coordinates under $P_D$, as does the added observation noise. Hence, $F_D=\bigotimes_{j=1}^d F_{D,j}$ for its marginal laws $F_{D,j}$. The retained vectors have laws $F_*^{\otimes k}$ and $F_D^{\otimes k}$ under $P_*$ and $P_D$, respectively. Since $A$ and $B$ are common to both models, the same function of $y_{p+1:T}$ gives the $k$ retained vectors under either model. Passing from the trajectory to these vectors cannot increase KL divergence, so
    \[ \mathrm{KL}(P_*\|P_D)\geq\mathrm{KL}(F_*^{\otimes k}\|F_D^{\otimes k})=k\,\mathrm{KL}(F_*\|F_D). \]
    For the equality, independence makes the joint log density ratio a sum of $k$ single-vector log density ratios, each with expectation $\mathrm{KL}(F_*\|F_D)$ under the true model.
    
    Writing $f_*$, $f_{*,j}$ and $f_{D,j}$ for the corresponding densities, split the log density ratio as
    \[ \log\frac{f_*(w)}{\prod_j f_{D,j}(w_j)}=\log\frac{f_*(w)}{\prod_j f_{*,j}(w_j)}+\sum_j\log\frac{f_{*,j}(w_j)}{f_{D,j}(w_j)}. \]
    Integration under $F_*$ gives $\mathrm{KL}(F_*\|F_D)=\mathcal I_*+\sum_j\mathrm{KL}(F_{*,j}\|F_{D,j})\geq\mathcal I_*$. The single-vector divergence is finite because adding the same independent noise $\xi-\xi'$ to either Gaussian increment cannot increase KL divergence. Hence, $\mathrm{KL}(F_*\|F_D)\leq\mathrm{KL}(N(0,C_*)\|N(0,C_D))<\infty$, and $\mathcal I_*<\infty$. For $k\geq1$, the preceding inequalities give $\mathrm{KL}(P_*\|P_D)\geq k\mathcal I_*$. For $k=0$, the same inequality follows from nonnegativity of KL divergence. Thus, for $k=\lfloor T_0/2\rfloor$,
    \begin{equation}\label{eq:sv_diagonal_kl_lower}
        \mathrm{KL}(P_*\|P_D)\geq\lfloor T_0/2\rfloor\,\mathcal I_*.
    \end{equation}
    Applying the lower bound \eqref{eq:sv_diagonal_kl_lower} to the first divergence in \eqref{eq:sv_score_kl_difference} and the upper bound \eqref{eq:sv_network_kl_upper} to the divergence being subtracted gives
    \[ \mathcal G_{T_0}=\mathrm{KL}(P_*\|P_D)-\mathrm{KL}(P_*\|P_G)\geq\lfloor T_0/2\rfloor\,\mathcal I_*-T_0\mathcal K_G, \]
    which proves \eqref{eq:sv_log_score_gain}.
\end{proof}

\section{Posterior updates for the stochastic-volatility model}\label{app:sv_sampler_details}
Throughout, $T_0=T-p$, time sums run from $p+1$ to $T$, and each conditional uses the current values of the remaining blocks.

\paragraph{VAR coefficients and contemporaneous matrix.}
Fix $A,H,\tau$, and recall that $b=\operatorname{vec}(B)$, stacking the columns of $B$. Since $\Sigma_t^{-1}=A^\top\Lambda_t^{-1}A$ and $Bx_t=(x_t^\top\otimes I_d)b$, the terms in \eqref{eq:sv_exact_loglik} that depend on $B$ are
\[ -\frac12\sum_t (y_t-Bx_t)^\top\Sigma_t^{-1}(y_t-Bx_t)=-\frac12 b^\top Q_{\mathrm{like}}b+b^\top c_B+\mathrm{const}, \]
where $Q_{\mathrm{like}}=\sum_t(x_tx_t^\top)\otimes\Sigma_t^{-1}$ and $c_B=\sum_t\operatorname{vec}(\Sigma_t^{-1}y_tx_t^\top)$. Adding the log prior from Section~\ref{subsec:priors} and completing the square gives
\[ b\mid\cdot\sim N(Q_{\mathrm{post}}^{-1}c_B,Q_{\mathrm{post}}^{-1}),\qquad Q_{\mathrm{post}}=Q_{\mathrm{like}}+\operatorname{blockdiag}\big(\kappa I_d,\tau(I_{dp}\otimes L_B)\big). \]

For the update of $A$, fix $B,H$ and set $r_t=y_t-Bx_t$ and $u_t=Ar_t$. Since $A$ is lower triangular with unit diagonal, we have $\det A=1$ and $u_{1,t}=r_{1,t}$. Hence, the likelihood in \eqref{eq:sv_exact_loglik}, viewed as a function of the free rows of $A$, is proportional to
\[ \prod_{j=2}^d \exp\left(-\frac12\sum_{t=p+1}^T e^{-h_{j,t}}\big(r_{j,t}+a_j^\top r_{1:(j-1),t}\big)^2\right). \]
Each factor depends on a single $a_j$. Since the row priors in \eqref{eq:prior_A} are independent, the conditional posterior also factors over rows.

For row $j$, let $v_j$ have entries $-r_{j,t}$, let $Z_j$ have rows $r_{1:(j-1),t}^\top$, and set
\[ W_j=\operatorname{diag}(e^{-h_{j,p+1}},\ldots,e^{-h_{j,T}}). \]
Then, $v_j-Z_ja_j$ has entries $-u_{j,t}$. Combining the row likelihood with \eqref{eq:prior_A} and expanding the quadratic gives
\begin{align*}
    \log p(a_j\mid\cdot)
    &=-\frac12(v_j-Z_ja_j)^\top W_j(v_j-Z_ja_j)-\frac{1}{2\alpha_A}a_j^\top a_j+\mathrm{const}\\
    &=-\frac12 a_j^\top P_j a_j+a_j^\top Z_j^\top W_jv_j+\mathrm{const},
\end{align*}
where $P_j=Z_j^\top W_jZ_j+\alpha_A^{-1}I_{j-1}\succ0$. Set $\mu_j=P_j^{-1}Z_j^\top W_jv_j$. Since $P_j\mu_j=Z_j^\top W_jv_j$, the last line equals $-\frac12(a_j-\mu_j)^\top P_j(a_j-\mu_j)+\mathrm{const}$. Thus, $a_j\mid\cdot\sim N(\mu_j,P_j^{-1})$.

\paragraph{Conditional proposal for one volatility path.}
Fix $B,A,\tau_h$ and the other volatility paths $H_{-j}$. The orthogonalized residuals $u_{j,t}=[A(y_t-Bx_t)]_j$ are then known. Once the residuals have been computed, write $x=(x_p,\ldots,x_T)$ for a candidate path of series $j$. Within the path update, $x_t$ denotes a candidate value of the scalar log variance $h_{j,t}$. To obtain the conditional state prior, fix $\Delta h_{-j,t}$ and write $w=\Delta h_{j,t}$ and $b_{j,t}=\sum_{k\ne j}(L_h)_{jk}\Delta h_{k,t}$. By \eqref{eq:network_RW} and symmetry of $L_h$, the terms in the log increment density that depend on $w$ are
\[ -\frac{\tau_h}{2}\big((L_h)_{jj}w^2+2b_{j,t}w\big)=-\frac{\tau_h(L_h)_{jj}}{2}\left(w+\frac{b_{j,t}}{(L_h)_{jj}}\right)^2+\mathrm{const}. \]
Reading off the mean and variance gives
\begin{equation}\label{eq:sv_conditional_increment}
    \Delta h_{j,t}\mid\Delta h_{-j,t},\tau_h\sim N(d_{j,t},q_j),\qquad d_{j,t}=-\frac{\sum_{k\ne j}(L_h)_{jk}\Delta h_{k,t}}{(L_h)_{jj}},\qquad q_j=\frac{1}{\tau_h(L_h)_{jj}}.
\end{equation}
Since the joint increment density in \eqref{eq:network_RW} factors over dates, these conditional increments are independent across dates given $H_{-j}$ and $\tau_h$ under the state prior.

Thus, the conditional state equation is $x_t=x_{t-1}+d_{j,t}+\epsilon_t$, with $\epsilon_t\sim N(0,q_j)$. When $L_h=L_\varepsilon$, the drift $d_{j,t}$ is the weighted sum of the neighbors' increments divided by $D_{jj}+\varepsilon$. Together with $x_p\sim N(0,s_{h,0}^2)$, this state equation defines the conditional path prior $p_{0j}(x)$. By \eqref{eq:sv_exact_loglik}, the exact conditional posterior of the path is
\[ \pi_j(x)\propto p_{0j}(x)e^{\ell_j(x)},\qquad \ell_j(x)=-\frac12\sum_t\big(x_t+u_{j,t}^2e^{-x_t}\big). \]
Although the path prior is Gaussian, the term $u_{j,t}^2e^{-x_t}$ makes the log likelihood nonquadratic in $x_t$.

To construct a proposal, observe that for $u_{j,t}\ne0$ the model gives $z^*_{j,t}=2\log|u_{j,t}|=h_{j,t}+\log z_{j,t}^2$. We use the seven-component normal mixture of \citet{kim1998stochastic} to approximate the distribution of $\log z_{j,t}^2$. Denote its weights, means, and variances by $(\omega_r,m_r,v_r)_{r=1}^7$, and let $\varphi(\cdot;\mu,v)$ denote the $N(\mu,v)$ density. At an exactly zero residual we set $z^*_{j,t}=\log(10^{-4})$ for the proposal and retain $u_{j,t}=0$ in $\ell_j$. The auxiliary likelihood is
\[ g_j(x)=\prod_t\sum_{r=1}^7\omega_r\varphi(z^*_{j,t};x_t+m_r,v_r). \]
Given the current path $x$, draw the indicators $s_t$ independently over time with probabilities proportional to $\omega_r\varphi(z^*_{j,t};x_t+m_r,v_r)$, for $r=1,\ldots,7$. Under the auxiliary model, the adjusted observation $y_t^*=z^*_{j,t}-m_{s_t}$ satisfies $y_t^*\mid x_t,s_t\sim N(x_t,v_{s_t})$. We draw a proposed path $x'$ from this auxiliary Gaussian model by forward filtering and backward sampling.

\begin{itemize}
    \item \emph{Forward filtering.} Let $m_{t|t}$ and $P_{t|t}$ denote the filtered mean and variance of $x_t$ given the adjusted observations through time $t$, with the indicators held fixed. Initialize $m_{p|p}=0$ and $P_{p|p}=s_{h,0}^2$. For $t=p+1,\ldots,T$, the state equation gives the predicted mean $m_{t|t-1}=m_{t-1|t-1}+d_{j,t}$ and variance $P_{t|t-1}=P_{t-1|t-1}+q_j$. After observing $y_t^*$, update
    \[ K_t=\frac{P_{t|t-1}}{P_{t|t-1}+v_{s_t}},\qquad m_{t|t}=m_{t|t-1}+K_t(y_t^*-m_{t|t-1}),\qquad P_{t|t}=(1-K_t)P_{t|t-1}. \]
    \item \emph{Backward sampling.} Draw $x'_T\sim N(m_{T|T},P_{T|T})$. For $t=T-1,\ldots,p$, condition on the sampled state $x'_{t+1}$. Given $x'_{t+1}$, later states and observations provide no further information about $x_t$. Thus, the backward conditional density is proportional to the filtered density at $t$ times the transition density evaluated at $x'_{t+1}$. As a function of $x_t$, its log density is
    \[ -\frac{(x_t-m_{t|t})^2}{2P_{t|t}}-\frac{(x_t-(x'_{t+1}-d_{j,t+1}))^2}{2q_j}+\mathrm{const}. \]
    The resulting Gaussian has variance $R_t=\left(\frac{1}{P_{t|t}}+\frac{1}{q_j}\right)^{-1}$ and mean $R_t\left(\frac{m_{t|t}}{P_{t|t}}+\frac{x'_{t+1}-d_{j,t+1}}{q_j}\right)$. Set $J_t=\frac{P_{t|t}}{P_{t|t}+q_j}=\frac{P_{t|t}}{P_{t+1|t}}$. Then, $\frac{R_t}{P_{t|t}}=1-J_t$ and $\frac{R_t}{q_j}=J_t$. Using $m_{t+1|t}=m_{t|t}+d_{j,t+1}$, we therefore draw
    \[ x'_t\sim N\left(m_{t|t}+J_t(x'_{t+1}-m_{t+1|t}),\,(1-J_t)P_{t|t}\right). \]
    Together, these draws give a sample of the entire path, including $x'_p$, conditional on the adjusted observations and indicators under the auxiliary Gaussian model.
\end{itemize}

\paragraph{Metropolis--Hastings correction.}
The proposal uses the mixture likelihood $g_j$, while the exact path posterior uses $e^{\ell_j}$. Let $k_j(x'\mid x)$ denote the proposal density after summing over the indicators, and write $\widetilde\pi_j(x)\propto p_{0j}(x)g_j(x)$ for the auxiliary path posterior. Drawing the indicators given $x$ and then drawing $x'$ given the indicators yields
\[ \widetilde\pi_j(x)k_j(x'\mid x)=\sum_s\widetilde\pi_j(s)\widetilde\pi_j(x\mid s)\widetilde\pi_j(x'\mid s)=\widetilde\pi_j(x')k_j(x\mid x'). \]
The middle expression is symmetric in $x$ and $x'$, so the proposal is reversible with respect to $\widetilde\pi_j$. The Metropolis--Hastings ratio therefore reduces to
\[ \frac{\pi_j(x')k_j(x\mid x')}{\pi_j(x)k_j(x'\mid x)}=\frac{\pi_j(x')\widetilde\pi_j(x)}{\pi_j(x)\widetilde\pi_j(x')}=\frac{\exp(\ell_j(x'))/g_j(x')}{\exp(\ell_j(x))/g_j(x)}, \]
since the exact and auxiliary posteriors contain the same path prior. We accept the entire proposed path with probability
\begin{equation}\label{eq:sv_node_acceptance}
    \alpha_j(x,x')=\min\left\{1,\exp\big(C_j(x')-C_j(x)\big)\right\},\qquad C_j(x)=\ell_j(x)-\log g_j(x).
\end{equation}
We evaluate $g_j$ by summing over all seven mixture components at each date. On rejection we retain $x$. The retained path enters the conditional drift in \eqref{eq:sv_conditional_increment} when updating the next series.

\paragraph{Volatility precision and rescaling of the paths.}
Given the current paths, the $T_0$ Gaussian increments in \eqref{eq:network_RW} and the prior in \eqref{eq:tauh_prior} yield
\begin{equation}\label{eq:tauh_posterior}
    \tau_h\mid H\sim\operatorname{Gamma}\left(a_h+\frac{dT_0}{2},\,b_h+\frac12\sum_t\Delta h_t^\top L_h\Delta h_t\right).
\end{equation}
Following this draw, set $\rho=\log\tau_h$ and $V_t=\sqrt{\tau_h}(h_t-h_p)$, with $V_p=0$. In the scale update, hold $h_p$ and $V_{p+1:T}$ fixed. Each candidate $\rho$ then determines a volatility path $H(\rho)$ through $h_t(\rho)=h_p+e^{-\rho/2}V_t$.

To derive the conditional density of $\rho$, note that $\Delta V_t=\sqrt{\tau_h}\Delta h_t$. By \eqref{eq:network_RW}, the standardized increments $\Delta V_t$ are independent $N(0,L_h^{-1})$ vectors conditional on $\tau_h$. Their joint density is therefore the same for every $\rho$. The initial law of $h_p$ is also independent of $\rho$. Thus, the only factors that depend on $\rho$ are its prior density and the observation likelihood evaluated at $H(\rho)$. Under the Gamma prior in \eqref{eq:tauh_prior}, the change of variable $\tau_h=e^\rho$ gives
\[ p(\rho)\propto (e^\rho)^{a_h-1}e^{-b_he^\rho}e^\rho=\exp\left(a_h\rho-b_he^\rho\right), \]
where the final factor $e^\rho$ on the left is the Jacobian. Adding the log likelihood in \eqref{eq:sv_exact_loglik} gives
\begin{equation}\label{eq:sv_scale_density}
    \log p(\rho\mid B,A,h_p,V_{p+1:T},Y)=a_h\rho-b_he^\rho+\ell\big(B,A,H(\rho)\big)+\mathrm{const}.
\end{equation}
We update $\rho$ with one univariate slice transition \citep{neal2003slice}, using stepping out and shrinkage with initial bracket width $0.5$. We then set $\tau_h=e^\rho$ and reconstruct $H=H(\rho)$.

\paragraph{Coefficient precision.}
With lag precision matrix $L_B$, the final draw is
\[ \tau\mid\widetilde B\sim\operatorname{Gamma}\left(a_\tau+\frac{d^2p}{2},\,b_\tau+\frac12\operatorname{tr}(\widetilde B^\top L_B\widetilde B)\right). \]

\paragraph{One-step predictive moments.}
At fixed $h_T$ and $\tau_h$, \eqref{eq:network_RW} gives
\[ \mathbb E[e^{h_{j,T+1}}\mid h_T,\tau_h]=\exp\left(h_{j,T}+\frac{(L_h^{-1})_{jj}}{2\tau_h}\right). \]
This conditional moment is finite. Integrating it over $\tau_h\mid H$ in \eqref{eq:tauh_posterior} gives an infinite moment because $(L_h^{-1})_{jj}>0$ and the exponential in $1/\tau_h$ dominates any power of $\tau_h$ near zero. Section~\ref{sec:simulation_progress} evaluates a plug-in covariance forecast. The payroll application in Section~\ref{sec:realdata} evaluates the joint predictive density at the released growth vector, averaging the conditional Gaussian density in \eqref{normal_12_density_forecasting} over the next log-volatility innovation and the parameter posterior. This calculation does not require a finite predictive covariance.

The same distinction applies to the point forecast. Let $u_{j,T+1}=e^{h_{j,T+1}/2}z_{j,T+1}$ and $v_j=(L_h^{-1})_{jj}$. Then,
\[ \mathbb E\big[|u_{j,T+1}|\mid H,\tau_h\big]=\sqrt{\frac{2}{\pi}}\exp\left(h_{j,T}/2+\frac{v_j}{8\tau_h}\right). \]
Integrating over $\tau_h\mid H$ gives an infinite first absolute moment. By symmetry, the positive and negative parts of $u_{j,T+1}$ both have infinite expectation, so its predictive mean is undefined. We therefore report $\mathbb E[B\mid Y]x_{\mathrm{new}}$ as a point forecast of the VAR location.

\section{Payroll data and release vintages}\label{app:payroll_vintages}

We obtain historical vintages of seasonally adjusted state nonfarm payroll employment from \href{https://alfred.stlouisfed.org/}{ALFRED} and the corresponding releases from the \href{https://www.bls.gov/bls/news-release/laus.htm}{BLS archive of state employment and unemployment releases}. For example, when we forecast January 2023 payroll growth in Illinois on January 24, the \href{https://alfred.stlouisfed.org/graph/alfredgraph.csv?id=ILNA&vintage_date=2023-01-24}{ALFRED vintage for Illinois (series ILNA)} reported December employment of $6101.2$ thousand. This was the December figure available to the forecaster. Table~3 of the \href{https://www.bls.gov/news.release/archives/laus_03132023.htm}{March 13, 2023 BLS release} subsequently reported a revised December level of $6091.6$ thousand and a preliminary January level of $6105.9$ thousand. We therefore score the January forecast against a realized growth rate of $100\log(6105.9/6091.6)=0.23447$ after rounding.

\end{document}